\documentclass[twocolumn]{IEEEtran}
\usepackage{amsmath,amsfonts}
\usepackage{algorithmic}
\usepackage{algorithm}
\usepackage{array}
\usepackage[caption=false,font=normalsize,labelfont=sf,textfont=sf]{subfig}
\usepackage{textcomp}
\usepackage{stfloats}
\usepackage{url}
\usepackage{verbatim}
\usepackage{graphicx}
\usepackage{cite}
\usepackage{enumitem}
\usepackage{textcase}
\usepackage{multirow}
\usepackage{makecell}
\usepackage{array}
\usepackage{xcolor}
\usepackage{xcolor}
\usepackage{eso-pic}

\newcommand{\submissionnotice}{%
    \AddToShipoutPictureBG*{%
        \AtPageUpperLeft{%
            \raisebox{\dimexpr-4mm-\height\relax}{%
                \makebox[\paperwidth][c]{%
                    \setlength{\fboxrule}{1.2pt}%
                    \setlength{\fboxsep}{6pt}%
                    \fcolorbox{red}{white}{%
                        \parbox{0.85\textwidth}{%
                            \centering\color{red}\bfseries\small
                            This work has been submitted to the IEEE for possible
                            publication. Copyright may be transferred without
                            notice, after which this version may no longer be
                            accessible.
                        }%
                    }%
                }%
            }%
        }%
    }%
}

\begin{document}
\bstctlcite{IEEEexample:BSTcontrol}

\title{Pilot-Efficient Channel Reconstruction and Port Selection for Multi-User Fluid Antenna Systems}


\author{
Tharindu~D.~Thilakarathna,~\IEEEmembership{Student Member,~IEEE,}
Peter~J.~Smith,~\IEEEmembership{Fellow,~IEEE,}
Himal~A.~Suraweera,~\IEEEmembership{Senior Member,~IEEE,}
Margreta~Kuijper,~\IEEEmembership{Senior Member,~IEEE,}
Thusara C. Mithrasena,~\IEEEmembership{Student Member,~IEEE,}
and Rajitha~Senanayake,~\IEEEmembership{Member,~IEEE}

\thanks{The conference version of this paper was presented at the Workshop on Fluid Antenna Systems, IEEE ICC 2026, Glasgow, Scotland, May 24--28, 2026~\cite{icc26}.}
\thanks{T. D. Thilakarathna, T. C. Mithrasena, M. Kuijper, and R. Senanayake are with the Department of Electrical and Electronic Engineering, University of Melbourne, Parkville, VIC 3010, Australia (e-mail:
{\{marukonamuhandiramge.1, pmithrasena\}@student.unimelb.edu.au.}; \{mkuijper, rajitha.senanayake\}@unimelb.edu.au.}
\thanks{P. J. Smith is with the School of Mathematics and Statistics, Victoria University of Wellington, Wellington, New Zealand (e-mail: peter.smith@vuw.ac.nz).}
\thanks{H. A. Suraweera is with the Department of Electrical and Electronic Engineering, University of Peradeniya, Peradeniya 20400, Sri Lanka (e-mail: himal@eng.pdn.ac.lk).}
}

\submissionnotice
\maketitle
\begin{abstract}
This paper focuses on pilot-efficient channel reconstruction and port selection for multi-user discrete fluid antenna systems (FASs). The objective is to maximize the uplink sum rate, while reducing the
pilot overhead required to obtain channel state information
(CSI) over all ports. To overcome the impracticality of assuming perfect CSI, we propose a Gaussian process (GP)-based channel reconstruction framework that estimates the full channel matrix from noisy observations collected at a limited number of ports. Specifically, for Rician fading, multiple signal classification (MUSIC) is utilized to estimate the angle-of-arrival, after which the average channel gain and Rician $K$-factor are estimated. We further introduce a novel port observation strategy alongside three low-complexity port selection algorithms: max-span, sequential, and orthogonal port selection. Simulation results demonstrate that our framework effectively enables multi-user port selection using limited observations, with max-span offering a flexible performance-complexity trade-off.
\end{abstract}

\section{Introduction}
Fluid antenna systems (FASs) have emerged as a promising
antenna technology for next-generation wireless communications,
enabling dynamic reconfiguration of antenna positions to
improve spatial diversity and spectral efficiency
\cite{WK_New_Surv_Turor_25}.
By exploiting spatial variations in the wireless channel,
FASs can achieve diversity and multiplexing gains while
reducing the required number of radio-frequency (RF)
components \cite{Wong_FCN_2022}.
To fully exploit the potential of FAS, however, identifying and selecting
the most favorable antenna positions is critical. In discrete FAS, this becomes a port selection problem, where one or more ports are selected from a predefined set to maximize system performance. This problem has been widely studied in both single-user and multi-user scenarios. Port selection is tightly coupled with channel estimation, because the best ports can be identified only when their channel conditions are accurately known. However, most existing port selection methods assume perfect channel state information (CSI) \cite{tang2024capacity, efrem2024transmit,ceo}, which is impossible to obtain in practice. In the following we discuss the existing work related to both channel estimation and port selection in FASs and highlight the significant gaps filled by this paper.
\subsection{Related Work}
\subsubsection{Channel estimation} In practical FAS implementations, one major challenge is the limited time available for CSI acquisition because the channels must be learned quickly within each coherence time to identify the best ports and leave sufficient time for data transmission. Another limitation is that only a limited number of RF components are available, while channels at a large number of ports must be estimated. Hence, acquiring CSI for all ports results in excessive pilot overhead, making CSI acquisition a major limiting factor for FAS performance \cite{lmmse_seq}.
    
    To address this issue, several pilot reduced channel estimation approaches have been proposed. For example, \cite{cs,mmcsi,spar_exploit,cs-omp} perform channel estimation under the sparse channel assumption. However, sparsity-based methods degrade performance in rich-scattering environments, where the channel contains many significant paths. For rich-scattering environments, a Gaussian process (GP)-based channel estimation method has been proposed for single-user scenarios in \cite{sbar}. The studies in \cite{stgp,jitter} extend this approach by incorporating spatio-temporal covariance and spatial jitter effects. In contrast, \cite{oversample} proposes an oversampling based Nyquist reconstruction method, which requires many pilots. For multi-user scenarios, a skip-enabled linear minimum mean squared error (LMMSE) \cite{lmmse_rich}, and a sequential LMMSE channel estimator \cite{lmmse_seq} have been proposed. These LMMSE-based methods rely on sequential pilot-based port measurements, which often incur high training overhead for large FASs. 
     More recently, \cite{ML_2026_CE} proposed learning-based channel reconstruction using limited observations, but this requires time-consuming sequential port measurements.
\subsubsection{Port selection}
    In the context of single-user scenarios, port selection is mainly performed using classical signal processing and learning-based methods. For example, \cite{chai2022port} presents two learning-based approaches and an analytical approach for port selection, while \cite{eskandari2025port}, \cite{zhang2023fast}, and \cite{low_pow} exploit spatial correlation among ports for learning-based port selection. In contrast to learning-based methods, a least-squares regression method for port selection is proposed in \cite{mmwave}. More recently, GP-based interpolation methods have been proposed for single-user FAS port selection \cite{stgp,jitter}.

    In multi-user scenarios, port selection becomes more challenging than in single-user scenarios due to the inter-user interference and large number of possible port combinations. In \cite{tang2024capacity}, antenna position optimization is used to maximize the capacity of multi-user FAS, with majorization--minimization, gradient descent, and exhaustive search methods. For joint transmit and receive port selection in fluid multiple-input multiple-output (MIMO) systems, the studies in \cite{efrem2024transmit,ceo} employ joint convex relaxation-based algorithms and cross-entropy optimization, respectively. More recently, \cite{tcom_uplink} proposed a genetic algorithm-based method and a projected accelerated gradient algorithm for antenna position optimization in multi-user MIMO-FAS. However, these iterative optimization methods, as well as exhaustive search, often incur high computational complexity. Several studies have investigated learning-based port selection methods for multi-user FAS scenarios, including bandit learning \cite{gp_bandit,bandit}, deep reinforcement learning \cite{dqn,drl}, and liquid neural-network \cite{alvim2025lnn} approaches. 
Although learning-based methods achieve promising performance
and can offer fast online inference once trained,
they typically require substantial training samples
and computational resources \cite{drl_survey}. Furthermore, changes in
channel conditions often require additional
training to maintain satisfactory performance
\cite{drl3}.
\subsection{Our Contributions}

To fill the gaps noted above, this paper investigates, for the first time, GP-based channel reconstruction and training-free receive-port selection in a multi-user FAS framework. The main contributions are summarized as follows:
\begin{itemize}
    \item We develop an efficient multi-user FAS channel reconstruction framework for Rician and Rayleigh fading environments that uses noisy channel observations collected at a limited number of ports, together with a geometry-based port observation strategy that does not require prior CSI. For Rician fading, we also develop a pilot-based parameter estimation procedure for GP reconstruction.

    \item We propose three low-complexity, training-free port selection
    algorithms, namely max-span, sequential, and orthogonal
    port selection, under reconstructed CSI, designed for
    practical scenarios including small inter-port spacing,
    a small number of transmitters, and strong
    line-of-sight (LoS) Rician fading conditions.

    \item We derive analytical channel reconstruction mean squared error (MSE)
    expressions accounting for mean and covariance mismatch
    under Rician fading, along with closed-form expressions
    for the minimum achievable MSE
    for both Rayleigh and Rician fading.

    \item We demonstrate that the  proposed GP-based framework achieves high channel reconstruction accuracy and attains more than 80\% of the perfect CSI sum rate at lower inter-port spacings. Moreover, the proposed max-span port selection algorithm achieves near optimum performance under reconstructed CSI while maintaining considerably lower complexity. 
    
\end{itemize}
The remainder of this paper is organized as follows. Sections II–V present the multi-user FAS model, GP-based channel reconstruction, low-complexity port selection, and performance analysis, respectively. Section VI presents numerical results, and Section VII concludes the paper.
    
\section{Multi-user FAS Model}
\begin{figure}[tbp]
    \centering
    \includegraphics[width=0.45\textwidth,height=6.0cm]{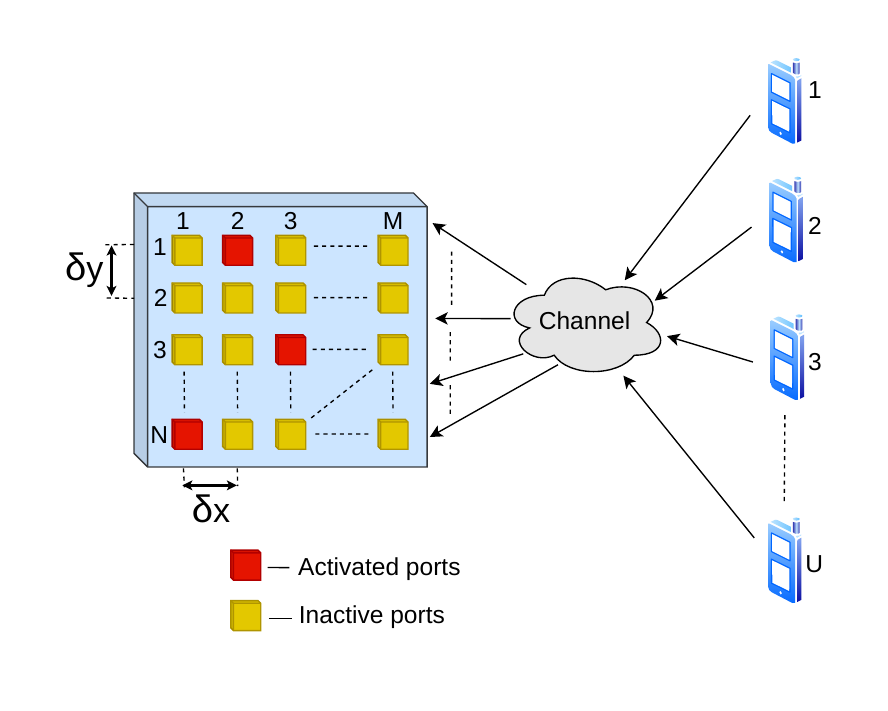} 
    \caption{System model with $U$ single antenna transmitters and a 2D discrete fluid antenna receiver.}
\end{figure}

We consider the uplink of a multi-user communication setup as illustrated in Fig.~1. The signals transmitted by \(U\) single-antenna transmitters are captured by a receiver equipped with a two-dimensional (2D) FAS. The FAS employs a compact pixel-based architecture \cite{Zhang_IOJAP_2025}, in which the antenna surface is arranged as a rectangular grid containing \(N\) rows and \(M\) columns. Consequently, the total number of available ports is
$
M_{\mathrm{full}} = MN.$ The receiver is equipped with
$Q_{\mathrm{RF}}=\max(G,L)$ RF chains, where $G$ denotes the number
of ports simultaneously activated during channel acquisition and $L$
denotes the number of selected ports simultaneously activated during
data reception, with $L\geq U$.
This setup differs from fluid antenna multiple access
(FAMA), which exploits spatial port reconfiguration to identify
favorable interference conditions \cite{fama}, and from uplink compact ultra-massive
array (CUMA), which selects user-specific port subsets based on the
desired-link CSI and combines them through simple superposition \cite{cuma2026}. In contrast, the considered receiver
jointly serves the $U$ transmitters using a common set of $L$ receive
ports, enabling joint multi-user signal processing with a limited number of RF chains.
The inter-port spacings along the horizontal and vertical directions are denoted by \(\delta_x\) and \(\delta_y\), respectively. All spatial distances considered throughout this work are normalized with respect to the carrier wavelength. At time \(n\), the channel matrix between the \(U\) transmitters and the receiving FAS can be written as 
\begin{equation}
\mathbf H_{\mathrm{full}}(n)=
[\mathbf h_1(n),\mathbf h_2(n),\ldots,\mathbf h_U(n)]
\in\mathbb C^{M_{\mathrm{full}}\times U},
\end{equation}
where \(\mathbf h_u(n)\in\mathbb C^{ M_{\mathrm{full}}\times 1}\) denotes the channel vector between all FAS ports and the transmitter \(u\). To represent the channel evolution over $N_t$ time indices,
we define the channel vector for transmitter $u$ as
$
\mathbf h_{u}
=
\left[
\mathbf h_u^{T}(1),
\mathbf h_u^{T}(2),
\ldots,
\mathbf h_u^{T}(N_t)
\right]^{T}
\in\mathbb C^{N_tM_{\mathrm{full}}\times 1},
$
where $\mathbf h_u^{T}(n)$ denotes the transpose of $\mathbf h_u(n)$, and two consecutive time indices are separated by $T_s$ seconds. Accordingly, the channel coefficient between transmitter $u$ and port $i$ at time $n$ is given by
$
h_{i,u}(n)
=
[\mathbf h_{u}]_{i+(n-1)M_{\mathrm{full}}}.
$
For the considered multi-user 2D FAS, the channel between transmitter \(u\) and the \(i\)-th port is modeled under Rician fading. The channel coefficient at time \(n\) can be expressed as
\begin{equation}
h_{i,u}(n)
=
\sqrt{\frac{\beta_u K_u}{K_u+1}}\,a_{i,u}
+
\sqrt{\frac{\beta_u}{K_u+1}}
\left[\mathbf R^{1/2}\mathbf z_u\right]_{i+(n-1)M_{\mathrm{full}}},
\end{equation}
where \(\beta_u=\mathbb E[|h_{i,u} (n)|^2]\) denotes the average channel gain of transmitter $u$, \(K_u\)\ denotes the \(K\)-factor of transmitter \(u\), \(a_{i,u}\) denotes the steering vector element corresponding to the LoS component between the $i$-th port and transmitter $u$, 
$ \mathbf z_u\sim\mathcal{CN}(\mathbf 0,\mathbf I)
$ is the non-LoS (NLoS)
component and $\mathbf R$ denotes the joint spatio-temporal correlation matrix of the scattered component, normalized such that its diagonal elements are equal to one. 
We model the LoS steering component as 
\begin{equation}\notag
a_{i,u}
=
\exp\!\left(
j2\pi\big(
(p_i-1)\delta_x\sin\theta_u\sin\phi_u
+
(q_i-1)\delta_y\cos\theta_u
\big)
\right),
\end{equation}
where \(p_i\in\{1,\ldots,M\}\) and \(q_i\in\{1,\ldots,N\}\) denote the column and row indices of the \(i\)-th port, respectively, and \(\theta_u\) and \(\phi_u\) are the elevation and azimuth angles-of-arrival of transmitter \(u\).

To model the joint spatio-temporal correlation matrix given by $\mathbf R$, we first note that the channel varies across both the FAS ports and time, $\mathbf R$ captures spatial correlation among the ports and temporal correlation across time. Hence, it can be written as
$
\mathbf R=\mathbf R_t\otimes \mathbf R_s,
$
where $\mathbf R_s$ and $\mathbf R_t$ denote the spatial and temporal correlation matrices, respectively, and $\otimes$ is the Kronecker product. The spatial correlation between ports $i$ and $j$ is modeled using Jakes' model \cite{heath2018foundations} as
$
(\mathbf R_s)_{i,j}=J_0(2\pi D_{i,j}),
$
where $D_{i,j}$ is the Euclidean distance between ports $i$ and $j$, and $J_0(\cdot)$ denotes the zeroth-order Bessel function of the first kind. The temporal correlation between samples at time indices $n$ and $m$ is modeled as
$
(\mathbf R_t)_{n,m}=J_0(2\pi f_D T_s|n-m|),
$
where $f_D$ denotes the maximum Doppler frequency. Accordingly, the spatio-temporal correlation between channel coefficients at ports $i$ and $j$ observed at time indices $n$ and $m$ is given by 
\begin{equation}
(\mathbf R)_{(i,n),(j,m)}
=
J_0(2\pi D_{i,j})
J_0(2\pi f_D T_s|n-m|).
\end{equation}

To learn the channels and estimate $\mathbf H_{\mathrm{full}}(n)$ for each $n\in\{1,\ldots,N_t\}$, we perform channel estimation at
each time index $n$, with consecutive time instants separated by $T_s$. We refer to $T_s$ as the channel estimation interval. We first consider an ideal full port observation scenario in which the received signals at all $M_{\mathrm{full}}$ ports are available. Under this ideal scenario, at each time index $n$, the $U$ transmitters transmit $U$ orthogonal pilot symbols over $C$ time slots within each channel estimation interval\footnote {We assume that the channel remains approximately constant within each channel estimation interval.}, employing the pilot matrix $\mathbf{\Phi}\in\mathbb{C}^{C\times U}$, which satisfies $\mathbf{\Phi}^H\mathbf{\Phi}=C\mathbf{I}_U$, where $C\ge U$, and $\boldsymbol{\Phi}^{H}$ denotes the Hermitian transpose of $\boldsymbol{\Phi}$. Under this full port observation, the received pilot signal at time index $n$ is given by
\begin{equation}
\mathbf{Y}_{\mathrm{full}}(n) = \sqrt{P}\,\mathbf{H}_{\mathrm{full}}(n)\mathbf{\Phi}^T + \mathbf{N}_{\mathrm{full}}(n),
\end{equation}
where  $P$ denotes the transmit power of each transmitter, $\mathbf N_{\mathrm{full}}(n)\in\mathbb{C}^{M_{\mathrm{full}}\times C}$ denotes the corresponding additive noise matrix, whose entries are independent and identically distributed (i.i.d.) as $\mathcal{CN}(0,\sigma^2)$. As in the ideal case, observing channels for all $M_{\mathrm{full}}$ ports becomes more complex when $M_{\mathrm{full}}$ is large. In addition, it is problematic for an FAS with limited RF chains, because only a set of ports can be observed at a time. For the remaining ports, RF chain switching and extra pilot transmissions are required, increasing pilot overhead and hardware complexity. Therefore, in the following we propose a method that can estimate the channels of all ports using only a limited number of observations.

\section{Gaussian Process Based Channel Reconstruction}
Motivated by the difficulty of observing all $M_{\mathrm{full}}$ ports, we consider channel reconstruction from a limited set of observed ports. Therefore, in the following, we observe the received signals only from a subset of $G$-ports, where $G \ll M_{\mathrm{full}}$, and use these observations to reconstruct $\mathbf{H}_{\mathrm{full}}(n)$.
Let the observed port set be denoted by
$
\Omega = \{\omega_1,\omega_2,\ldots,\omega_G\}.$
Consequently, the observation selection matrix is defined as $\mathbf{S}$ and is constructed according to the chosen set of observation ports $\Omega$. Specifically, let $\mathbf{e}_k \in \{0,1\}^{M_{\mathrm{full}} \times 1}$ denote the $k$-th column of the identity matrix $\mathbf{I}_{M_{\mathrm{full}}}$. Then, the observation selection matrix is formed by arranging these canonical basis vectors corresponding to the indices in $\Omega$ as
$
\mathbf{S} = [\mathbf{e}_{\omega_1}, \mathbf{e}_{\omega_2}, \ldots, \mathbf{e}_{\omega_G}].
$
At time index $n$, the received pilot signals restricted to the observed port subset are obtained as
\begin{equation}
\mathbf{Y}(n) = \sqrt{P}\,\mathbf{H}(n)\mathbf{\Phi}^T + \mathbf{N}(n),
\end{equation}
where $\mathbf{H}(n) = \mathbf{S}^T\mathbf{H}_{\mathrm{full}}(n)\in\mathbb{C}^{G\times U}$ and $\mathbf{N}(n)\in\mathbb{C}^{G\times C}$ denotes the corresponding additive noise matrix, whose entries are i.i.d. as $\mathcal{CN}(0,\sigma^2)$.

\begin{algorithm}[t]
\caption{Construction of $\bar{\mathbf{D}}_G$}
\begin{algorithmic}[1]
\STATE \textbf{Input:} \(M_{\mathrm{full}}, G, \mathbf C=[c_1,\ldots,c_{M_{\mathrm{full}}}]\), where \(c_i\) is the coordinate of the \(i\)-th port
\STATE \textbf{Output:} $\bar{\mathbf{D}}_G$

\STATE Generate all \(\binom{M_{\mathrm{full}}}{G}\) possible \(G\)-port subsets and store them in \(\mathbf A\)

\FOR{each subset \(a \in \mathbf A\)}
    \STATE Compute the pairwise distance set
    \[
    \mathbf d_a=\{\|c_i-c_j\|_2: i,j\in a,\ i<j\}
    \]
    \STATE Sort \(\mathbf d_a\) in ascending order
\ENDFOR

\STATE For each $a \in \mathbf{A}$, rank $\mathbf{d}_a$ so that subsets with larger minimum distances receive higher ranks. This is done by comparing the smallest distances in $\mathbf{d}_a$; if they are equal, the next smallest distances are compared, and so on. The final ranks are stored in $\bar{\mathbf{D}}_G$.

\STATE \textbf{return} $\bar{\mathbf{D}}_G$
\end{algorithmic}
\end{algorithm}
We consider least-squares (LS) estimation to estimate the channels. After pilot transmission, the LS estimate of the observed channels is
\begin{equation}
\widehat{\mathbf H}(n)
=
\frac{1}{C\sqrt{P}}
\mathbf Y(n)\mathbf \Phi^*
=
\mathbf H(n)
+
\mathbf N_{\mathrm{LS}}(n),
\end{equation}
where $\mathbf \Phi^*$ denotes the complex conjugate of $\mathbf \Phi$, 
$\mathbf N_{\mathrm{LS}}(n)\in\mathbb C^{G\times U}
$ denotes the equivalent channel estimation noise matrix at time index $n$ after LS estimation, 
whose entries are i.i.d. as
$
\mathcal{CN}(0,\sigma_{\mathrm{LS}}^2),
$
with variance
$
\sigma_{\mathrm{LS}}^2
=
\frac{\sigma^2}{CP}.
$
These limited channel observations provide partial information about the full FAS channel. Since FAS channels exhibit spatial and temporal correlations, these partial observations can be used to infer the unobserved channel coefficients. This motivates the use of GP regression, which provides an effective framework for channel reconstruction from partially observed ports \cite{GP}. Hence, in the following we develop a GP-based channel reconstruction framework for multi-user fluid antenna systems.
\subsection{Which Ports to Observe?}
To construct the observation selection matrix $\mathbf{S}$, different observation port strategies can be used. For example, we can perform random observation (RO), where the ports are chosen randomly, or uniform observation, which is mainly suitable for one-dimensional FASs, where the observation ports can be chosen with equal spacing \cite{stgp,jitter}. In this paper, we propose a new port observation algorithm which decides the ports to be chosen for observation based on the Euclidean distances between them.

Our proposed method, named the max-span observation (MSO), is motivated by the max-span port selection algorithm (MS) presented in \cite{icc26}. This approach is motivated by the fact that widely separated ports generally experience lower spatial correlation, thereby providing richer spatial information for reconstructing unobserved channels. Furthermore, we do not require any prior CSI, as it is based on the fixed antenna element structure and the Euclidean distances between them.

In MSO, the max-span predefined set of  $G$-port combinations, denoted by $\bar{\mathbf{D}}_G$, is first constructed, according to the procedure described in Algorithm 1, which only depends on FAS geometry. After forming $\bar{\mathbf{D}}_G$, the highest-ranked subset is selected as the observation port set. If multiple subsets share the highest rank, one of them is selected randomly. The MSO strategy is illustrated in Fig.~2 for a $4 \times 4$ FAS. In Fig.~2(a), when $G=4$, MSO selects the four corner ports, i.e., $\Omega=\{1,4,13,16\}$. In Fig.~2(b), when $G=5$, MSO chooses the four corner ports and one central port. Due to symmetry, ports $6$, $7$, $10$, or $11$ may be chosen with equal probability, as the fifth port. This observation design is also consistent with MS, since the ports finally selected by MS often correspond to these spatially well-separated locations. Once the observation port set \(\Omega\) is determined, the observation selection matrix $\mathbf S$ is constructed as in Algorithm~2. As stated before, since this observation strategy depends only on the FAS geometry, it does not require prior CSI and can be performed offline.
\begin{figure}[tbp]
    \centering
\includegraphics[width=0.38\textwidth,height=3.4cm]{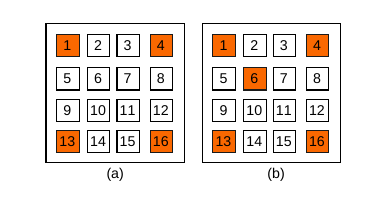} 
    \caption{Chosen observation ports (a) $G=4$ (b) $G=5$ scenarios using MSO for $4\times4$ FAS.}
\end{figure}

\subsection{GP-Based Reconstruction under Rayleigh Fading}

After choosing observation ports by utilizing MSO, our next objective is to reconstruct $\mathbf{H}_{\mathrm{full}}(n)$. To achieve this, we adopt covariance based GP regression \cite{sbar,stgp,jitter}. In GP regression, the channel coefficients are modeled as a stochastic process. The uncertainty of this process is reduced through kernel-based GP regression using the observed channel samples.

For Rayleigh fading (i.e., $K_u = 0,\ \forall u=1,\ldots,U$), the channel coefficients are modeled as zero-mean jointly complex Gaussian random variables, and hence the stochastic process is fully characterized by the spatio-temporal covariance matrix. In particular, the covariance between the channel coefficients at ports $i$ and $j$ observed at time indices $n$ and $m$ for transmitter $u$ is given by 
\begin{equation}
(\boldsymbol{\Sigma}_u)_{(i,n),(j,m)}
=
\mathbb{E}\!\left[
h_{i,u}(n)\,h_{j,u}^{*}(m)
\right]
=
\beta_u\,(\mathbf R)_{(i,n),(j,m)}.
\end{equation}
Since nearby ports and channels at adjacent time indices are spatially and temporally correlated, the observed channel samples provide information not only about the measured ports but also about the unobserved ports. Let 
\begin{equation}
\mathbf X
=
\left\{
(\omega_g,n_r)
:
g=1,\ldots,G,\;
r=n,\ldots,n-T_p
\right\}
\end{equation}
denote the set of observed spatio-temporal coordinates, where
$\omega_g\in\Omega$ denotes the $g$-th observed port index,
$n_r$ denotes the corresponding time index, and $T_p$ is a design parameter specifying the number of previous
consecutive time indices at which the channels are observed. For transmitter $u$, the noisy spatio-temporal observation
vector is then defined as 
\begin{equation}\notag
\mathbf y_u
=
\left[
\bar{\mathbf h}_{u}^{T}(n),
\bar{\mathbf h}_{u}^{T}(n-1),
\ldots,
\bar{\mathbf h}_{u}^{T}(n-T_p)
\right]^{T}
\in\mathbb C^{G(T_p+1)\times 1},
\end{equation} where
$
\bar{\mathbf h}_{u}(n_r)
=
[\widehat{\mathbf H}(n_r)]_{:,u}
$.

For the considered GP framework, we model channel coefficients as jointly complex Gaussian random variables. Accordingly, the joint distribution of the observed noisy channel vector $\mathbf y_u$ and the channel vector to be reconstructed, $\mathbf h_u(n)$, for transmitter $u$ can be expressed as
\begin{equation}
\begin{bmatrix}
\mathbf y_u \\
\mathbf h_u(n)
\end{bmatrix}
\sim
\mathcal{CN}
\left(
\mathbf 0,
\begin{bmatrix}
\boldsymbol{\Sigma}_u(\mathbf X,\mathbf X)+\sigma_{\mathrm{LS}}^2\mathbf I &
\boldsymbol{\Sigma}_u(\mathbf X,\mathbf X_*) \\
\boldsymbol{\Sigma}_u(\mathbf X_*,\mathbf X) &
\boldsymbol{\Sigma}_u(\mathbf X_*,\mathbf X_*)
\end{bmatrix}
\right),
\end{equation}
where \(\mathbf{X}_*=\{(i,n):i=1,\ldots,M_{\mathrm{full}}\}\) denotes the set of target spatio-temporal coordinates corresponding to all FAS ports at time \(n\). For transmitter $u$, and for any two sets of spatio-temporal coordinates
$\mathbf{X}_1$ and $\mathbf{X}_2$,
$\boldsymbol{\Sigma}_u(\mathbf{X}_1,\mathbf{X}_2)$ denotes the covariance
matrix formed by evaluating~(7) between the coordinates in
$\mathbf{X}_1$ and $\mathbf{X}_2$.

\begin{algorithm}[t]
\caption{Construction of \(\mathbf S\)}
\begin{algorithmic}[1]
\STATE \textbf{Input:} \(M_{\mathrm{full}}, G, \mathbf C=[c_1,\ldots,c_{M_{\mathrm{full}}}]\), where \(c_i\) is the coordinate of the \(i\)-th port
\STATE \textbf{Output:} $\mathbf{S}$

\STATE Form $\bar{\mathbf{D}}_G$ as in Algorithm 1
\STATE Find the highest-ranked subsets from $\bar{\mathbf{D}}_G$ and store them in \(\mathbf A_{\max}\)

\STATE Randomly choose one subset from \(\mathbf A_{\max}\) as the observation port set \(\Omega=\{\omega_1,\omega_2,\ldots,\omega_G\}\)

\STATE Construct the selection matrix $\mathbf{S} = [\mathbf{e}_{\omega_1}, \mathbf{e}_{\omega_2}, \ldots, \mathbf{e}_{\omega_G}]$

\STATE \textbf{return} \(\mathbf{S}\)
\end{algorithmic}
\end{algorithm}
Given the observations \(\mathbf y_u\), the posterior distribution of the channel is also complex Gaussian:
\begin{equation}
\mathbf h_u(n)
\mid
\mathbf y_u
\sim
\mathcal{CN}
\left(
\boldsymbol\mu_u,
\boldsymbol\Sigma_{u|\mathbf y_u}
\right),
\end{equation}
where the posterior mean and covariance are given by \cite{stgp} 
\begin{equation}
\boldsymbol\mu_u
=
\boldsymbol\Sigma_u(\mathbf X_*,\mathbf X)
\left(
\boldsymbol\Sigma_u(\mathbf X,\mathbf X)
+
\sigma_{\mathrm{LS}}^2\mathbf I
\right)^{-1}
\mathbf y_u,
\end{equation}
and 
\begin{align}
\boldsymbol\Sigma_{u|\mathbf y_u} &= \boldsymbol\Sigma_u(\mathbf{X}_*,\mathbf{X}_*) \notag \\
&\quad - \boldsymbol\Sigma_u(\mathbf{X}_*,\mathbf{X})
\left(
\boldsymbol\Sigma_u(\mathbf{X},\mathbf{X}) + \sigma_{\mathrm{LS}}^2\mathbf{I}
\right)^{-1}
\boldsymbol\Sigma_u(\mathbf{X},\mathbf{X}_*),
\end{align}
respectively. 
The linear GP estimator in (11) mitigates observation noise by exploiting spatio-temporal correlations and explicitly accounting for the LS noise variance $\sigma_{\rm LS}^2$.
The posterior mean \(\boldsymbol\mu_u\) is utilized as the reconstructed channel vector for transmitter \(u\) (i.e., $\widehat{\mathbf h}_u(n)=\boldsymbol\mu_u$). Repeating this procedure for all \(U\) transmitters yields the reconstructed full channel matrix\footnote{We assume that the transmitter channels are i.i.d.; therefore, GP reconstruction can be performed independently for each transmitter.}
$
\widehat{\mathbf H}_{\mathrm{full}}(n)
=
\left[
\widehat{\mathbf h}_1(n),
\widehat{\mathbf h}_2(n),
\ldots,
\widehat{\mathbf h}_U(n)
\right].
$
We extend this framework to Rician fading in the next subsection.

\subsection{Rician Parameter Estimation and GP Reconstruction}

Under Rician fading, the channel consists of a deterministic LoS component and a correlated NLoS component, resulting in a non-zero mean. Therefore, the dominant LoS parameters must first be estimated prior to GP reconstruction.

At time $n$, using the observed channel samples obtained from the
selected ports, we adopt the multiple signal classification (MUSIC) algorithm
\cite{music} to estimate the dominant LoS directions
corresponding to each transmitter, since it provides high angular resolution and accurate
angle-of-arrival estimation. Let
$
\mathbf Q_u
=
\left[
\mathbf q_u^{(n-T_p)},
\ldots,
\mathbf q_u^{(n)}
\right]
\in
\mathbb C^{G\times (T_p+1)},
$
denote the collection of noisy observed channel samples corresponding to transmitter \(u\) from channel samples over the time indices \(n-T_p\) to \(n\), where \(\mathbf q_u^{(i)}=[\widehat{\mathbf H}(i)]_{:,u}\)\footnote{
We assume that the elevation and azimuth angles corresponding to transmitter \(u\) remain approximately constant over the time indices \(n-T_p\) to \(n\), and are identical across all FAS ports.
}.

The sample covariance matrix for the transmitter $u$ is first computed as
$
\widehat{\boldsymbol\Sigma}_u
=
\frac{1}{T_p+1}
\mathbf Q_u
\mathbf Q_u^H.
$ Then, eigenvalue decomposition is applied to $\widehat{\boldsymbol\Sigma}_u$ to separate the signal and noise subspaces. Based on the orthogonality between the steering vectors and the noise subspace, the MUSIC algorithm is evaluated over the angular search grids. The elevation and azimuth angles corresponding to the maximum MUSIC spectrum are selected as\footnote{Although the NLoS component is spatially correlated and the historical
observations are temporally correlated, the dominant LoS component
remains distinguishable when it is sufficiently strong and its AoA
remains
approximately constant over the $T_p+1$ observation snapshots.} \cite{music}
\begin{equation}
(\widehat\theta_u,\widehat\phi_u)
=
\arg\max_{\theta_u,\phi_u}
\Gamma_{u,\mathrm{MUSIC}}(\theta_u,\phi_u),
\end{equation}
where $\widehat\theta_u$, $\widehat\phi_u$ denote the estimated elevation and azimuth angles of the transmitter $u$, respectively, and 
$
\Gamma_{u,\mathrm{MUSIC}}(\theta_u,\phi_u)
=
\frac{1}{
\mathbf a^H(\theta_u,\phi_u)
\mathbf E_u
\mathbf E_u^H
\mathbf a(\theta_u,\phi_u)
}.
$
Here, $\mathbf a(\theta_u,\phi_u)\in\mathbb C^{G\times 1}$ denotes the
column steering vector over the $G$ observed ports for transmitter $u$,
whose $i$-th entry is given by $a_{i,u}$, for $i\in\Omega$.
Moreover, $\mathbf E_u$ denotes the noise subspace obtained from the eigenvalue decomposition of $\widehat{\boldsymbol\Sigma}_u$.

Using the estimated LoS directions, the corresponding steering vector is constructed as 
\begin{equation}
\widehat{\mathbf a}_u
=
\mathbf a(\widehat\theta_u,\widehat\phi_u).
\end{equation}
Next, to estimate the LoS complex gain, we first compute the temporal
sample mean of the observed channel samples as
$
\overline{\mathbf q}_u
=
\frac{1}{T_p+1}
\sum_{i=n-T_p}^{n}\mathbf q_u^{(i)}.
$
Since temporal averaging reduces the zero-mean NLoS and noise
components, we model
$\overline{\mathbf q}_u \approx \alpha_u\widehat{\mathbf a}_u$.
The LoS complex gain is then estimated by solving
$\widehat{\alpha}_u
=\arg\min_{\alpha_u}
\|\overline{\mathbf q}_u-\alpha_u\widehat{\mathbf a}_u\|^2$,
which gives
\begin{equation}
\widehat{\alpha}_u
=
\frac{
\widehat{\mathbf a}_u^H\overline{\mathbf q}_u
}{
\widehat{\mathbf a}_u^H\widehat{\mathbf a}_u
}.
\end{equation}Accordingly, the estimated LoS mean vector is obtained as
$
\widehat{\boldsymbol\mu}_u
=
\widehat{\alpha}_u
\widehat{\mathbf a}_u,
$ and the residual matrix after removing the estimated LoS component is then expressed as 
\begin{equation}
\tilde{\mathbf{{Q}}}_u
=
\mathbf {Q}_u
-
\widehat{\boldsymbol\mu}_u
\mathbf 1_{T_p+1}^T,
\end{equation}
where \(\mathbf 1_{T_p+1}\) denotes the all-ones column vector of length \(T_p+1\). Using $\tilde{\mathbf{{Q}}}_u$, the NLoS power estimate is computed as
\begin{equation}
\widehat P_{\mathrm{NLoS},u}
=
\frac{1}{T_p+1}
\sum_{i=1}^{T_p+1}
\left\|
\tilde{\mathbf {{q}}}^{(i)}_u
\right\|^2
-
G\sigma_{\mathrm{LS}}^2,
\end{equation}
where $\tilde{\mathbf {{q}}}^{(i)}_u$ denotes the \(i\)-th column of $\tilde{\mathbf{{Q}}}_u$.
Similarly, the LoS power estimate is obtained as
$
\widehat P_{\mathrm{LoS},u}
=
\left\|
\widehat{\boldsymbol\mu}_u
\right\|^2.
$
Accordingly, the Rician \(K\)-factor estimate is given by 
\begin{equation}
\widehat K_u
=
\frac{
\widehat P_{\mathrm{LoS},u}
}{
\widehat P_{\mathrm{NLoS},u}
}.
\end{equation}
The channel gain estimate for the transmitter $u$ is computed as 
\begin{equation}
\widehat\beta_u
=
\frac{1}{G(T_p+1)}
\left\|
\mathbf Q_u
\right\|_F^2
-
\sigma_{\mathrm{LS}}^2,
\end{equation}
where \(\|\cdot\|_F\) denotes the Frobenius norm.
After estimating the Rician parameters, GP reconstruction is performed on the residual NLoS component, as the LoS component is deterministic and we reconstruct that directly from the estimated Rician parameters. The GP observation vector corresponding to the NLoS component is expressed as
\begin{equation}
\widetilde{\mathbf y}_u
=
\mathbf y_u
-
{\bar{\boldsymbol{\mu}}}_{u},
\end{equation}
where ${\bar{\boldsymbol{\mu}}}_{u}
\in\mathbb{C}^{G(T_p+1)\times 1}$denotes the estimated LoS component corresponding to the observed spatio-temporal coordinates. Since the LoS component is assumed to remain constant over the
$T_p+1$ channel samples, $\bar{\boldsymbol\mu}_{u}$
is constructed as $
{\bar{\boldsymbol{\mu}}}_{u}
=
\mathbf 1_{T_p+1}\otimes\widehat{\boldsymbol{\mu}}_u
$.
Then, the NLoS covariance for the $u$-th transmitter can be estimated as\footnote{In this first piece of work, we investigate the impact of estimating $\beta_u$
and $K_u$ on the channel reconstruction performance. To isolate these effects
and assess an upper bound on the achievable reconstruction performance, we
assume, for simplicity, that $\mathbf{R}$ is perfectly known and available
during reconstruction, as in \cite{stgp}.}
\begin{equation}
\boldsymbol{\Sigma}_u^{\mathrm{NLoS}}
=
\frac{
\widehat\beta_u
}{
\widehat K_u+1
}
\mathbf R.
\end{equation}
Following Sec.~III-B, the reconstructed NLoS channel vector for
transmitter $u$ under Rician fading is obtained as
\begin{equation}
\widehat{\mathbf g}_u
=
\boldsymbol{\Sigma}_u^{\mathrm{NLoS}}(\mathbf X_*,\mathbf X)
\left(
\boldsymbol{\Sigma}_u^{\mathrm{NLoS}}(\mathbf X,\mathbf X)
+
\sigma_{\mathrm{LS}}^2\mathbf I
\right)^{-1}
\widetilde{\mathbf y}_u.
\end{equation}
Finally, the reconstructed full Rician channel vector is obtained by
combining the estimated LoS component and the reconstructed
NLoS component as
$\widehat{\mathbf h}_u(n)=\widehat{\boldsymbol{\mu}}_{u,\mathrm{full}}
+\widehat{\mathbf g}_u$, where $\widehat{\boldsymbol{\mu}}_{u,\mathrm{full}}
=\widehat{\alpha}_u\mathbf a_{\mathrm{full}}(\widehat{\theta}_u,\widehat{\phi}_u)
\in\mathbb C^{M_{\mathrm{full}}\times 1}$,
and $\mathbf a_{\mathrm{full}}({\theta}_u,{\phi}_u)
\in\mathbb C^{M_{\mathrm{full}}\times 1}$ is a column vector, whose $i$-th entry is given by $a_{i,u}$, for $i=1,\ldots,M_{\mathrm{full}}$.
Repeating this procedure for all \(U\) transmitters results in the reconstructed full channel matrix $\widehat{\mathbf H}_{\mathrm{full}}(n).$

The above estimation stages determine the employed Rician GP
prior. Specifically, $(\widehat{\theta}_u,\widehat{\phi}_u)$
and $\widehat{\alpha}_u$ determine the estimated LoS mean,
whereas $\widehat{\beta}_u$ and $\widehat K_u$ determine
the NLoS covariance in (21).
To characterize parameter estimation errors, let
$\bar{\boldsymbol{\mu}}_u^{\rm true}$ and
$\boldsymbol{\mu}_{u,\rm full}^{\rm true}$ denote the
true LoS means over the observed spatio-temporal coordinates
and all FAS ports at time $n$, respectively, for transmitter $u$.
The corresponding mean estimation errors are
$\Delta\bar{\boldsymbol{\mu}}_u=
\bar{\boldsymbol{\mu}}_u-\bar{\boldsymbol{\mu}}_u^{\rm true}$
and
$\Delta\boldsymbol{\mu}_{u,\rm full}=
\widehat{\boldsymbol{\mu}}_{u,\rm full}-
\boldsymbol{\mu}_{u,\rm full}^{\rm true}$.
Define the GP reconstruction matrix based on the estimated
NLoS covariance as
$\mathbf K_u=
\boldsymbol{\Sigma}_u^{\rm NLoS}(\mathbf X_*,\mathbf X)
[\boldsymbol{\Sigma}_u^{\rm NLoS}(\mathbf X,\mathbf X)
+\sigma_{\rm LS}^2\mathbf I]^{-1}$.
Let $\mathbf K_u^{\rm cov}$ denote the corresponding GP reconstruction matrix
formed using the true NLoS covariance
$\boldsymbol{\Sigma}_u^{\rm NLoS,cov}
=\frac{\beta_u}{K_u+1}\mathbf R$.
Denoting the full Rician channel reconstructed using the
true channel statistics by $\mathbf h_u^{\mathrm{GP}}(n)$,
the posterior mean mismatch for transmitter $u$ is given by
\begin{equation}\notag
\begin{aligned}
\widehat{\mathbf h}_u(n)-\mathbf h_u^{\rm GP}(n)
={}&\Delta\boldsymbol{\mu}_{u,\rm full}
-\mathbf K_u\Delta\bar{\boldsymbol{\mu}}_u\\
&+(\mathbf K_u-\mathbf K_u^{\rm cov})
(\mathbf y_u-\bar{\boldsymbol{\mu}}_u^{\rm true}).
\end{aligned}
\end{equation}
Thus, LoS parameter-estimation errors affect the posterior
mean, while errors in $\widehat{\beta}_u$ and $\widehat K_u$
affect the GP reconstruction matrix. The resulting channel 
reconstruction MSE under mean and covariance mismatch
is characterized later in Sec.~V-A.
\section{Port Selection under Imperfect CSI}
After reconstructing the full channel matrix, for each communication instance, $L$-ports are selected from the FAS, where $L \geq U$. Let
\begin{equation}
\widehat{\mathbf H}_L(n)
=
\left[
\widehat{\mathbf h}_{L1}(n),
\widehat{\mathbf h}_{L2}(n),
\ldots,
\widehat{\mathbf h}_{LU}(n)
\right]
\in
\mathbb C^{L\times U},
\end{equation}
where \(\widehat{\mathbf h}_{Lu}(n)\in\mathbb C^{L\times 1}\) denotes the reconstructed channel vector of transmitter \(u\) over the selected \(L\)-ports, and $\widehat{\mathbf{H}}_{L}(n)\in\mathbb{C}^{L\times U}$ represents the effective channel matrix formed by the selected $L$-ports, extracted from $\widehat{\mathbf{H}}_{\mathrm{full}}(n)$ at time index $n$.

In this paper we consider LMMSE combining  \cite{heath2018foundations}, for which the combining matrix is given by
\begin{equation}
\mathbf W_L(n)
=
\left(
\widehat{\mathbf H}_L(n)\widehat{\mathbf H}_L^H(n)
+
\frac{\sigma^2}{P}\mathbf I_L
\right)^{-1}
\widehat{\mathbf H}_L(n).
\end{equation}
Let $
\mathbf W_L(n)
=
[
\mathbf w_1(n),
\mathbf w_2(n),
\ldots,
\mathbf w_U(n)
],
$
where \(\mathbf w_u(n)\) denotes the combining vector corresponding to transmitter \(u\). Since only estimated CSI is available in practice, port selection is performed based on the estimated signal-to-interference-plus-noise ratio (SINR) of transmitter $u$, which is computed as \cite{evm}
\begin{equation}
\resizebox{\columnwidth}{!}{$\displaystyle
\widehat{\mathrm{SINR}}_u(\widehat{\mathbf H}_L(n))
=
\frac{
  P\left|\mathbf w_u^H(n)\widehat{\mathbf h}_{Lu}(n)\right|^2
}{
  P
    \sum_{\substack{j=1\\j\neq u}}^{U}
    \left|\mathbf w_u^H(n)\widehat{\mathbf h}_{Lj}(n)\right|^2 + \sigma^2\left\|\mathbf w_u(n)\right\|^2
}
$}.
\end{equation}
Accordingly, the estimated sum rate based on the reconstructed CSI is calculated as
\begin{equation}
\widehat{R}(\widehat{\mathbf H}_L(n))=
B\sum_{u=1}^{U}\log_2[1+\mathrm{\widehat{SINR}}_u(\widehat{\mathbf H}_L(n))],
\end{equation}
where $B$ is the system bandwidth. 
The objective is to determine the optimal set of \(L\)-ports that maximizes the achievable sum rate based on the reconstructed CSI:
\begin{equation}
\widehat{R}^\star
=
\max_{\widehat{\mathbf H}_L(n)}
\widehat{R}(\widehat{\mathbf H}_L(n)).
\end{equation}
To obtain the optimal sum rate \(\widehat{R}^\star\), one must evaluate all possible \(L\)-port combinations in $\widehat{\mathbf H}_{\mathrm{full}}(n)
$ and select the best combination. However, this exhaustive search requires evaluating the sum rate for $\binom{M_{\mathrm{full}}}{L}$ possible port combinations, resulting in prohibitively high computational complexity. To address this, next we propose three low-complexity sub-optimal port selection algorithms.
\subsection{Max-Span Port Selection Algorithm (MS)}
The first algorithm that we propose takes into consideration the inter-port spacing among the FAS ports. An FAS can be deployed on a compact physical platform where the inter-port spacing is only a small fraction of the carrier wavelength. To achieve high spatial diversity in such compact FAS, it is important to maintain sufficient separation between the selected ports. Moreover, restricting the port selection process to widely separated ports can reduce the number of required ports and lower the CSI acquisition overhead. Motivated by these factors, we propose the max-span port selection algorithm, which identifies port combinations that maximize the spatial separation among the selected ports. First, $\bar{\mathbf{D}}_{L}$ is constructed according to Algorithm~1 by considering all possible $L$-port subsets instead of $G$-port subsets. After forming $\bar{\mathbf{D}}_{L}$, the top $f$ subsets are evaluated\footnote{In the case of tied ranks, the combinations are selected randomly.} using
$\widehat{\mathbf H}_{\mathrm{full}}(n)$, and (26). After evaluating the sum rate, we select the $L$-port combination with the highest sum rate.
 Algorithm 3 shows the pseudo code for the proposed max-span port selection algorithm. Since $\bar{\mathbf{D}}_{L}$ depends only on the FAS geometry and $L$, it can be constructed offline. Therefore, this offline calculation significantly reduces the
algorithm complexity.
Note that, the proposed MS is applicable to arbitrary FAS configurations, as it relies on pairwise Euclidean distances between ports and is not restricted to considered 2D rectangular geometry.
\begin{algorithm}[t]
\caption{Max-Span Port Selection}
\label{alg:MD}
\begin{algorithmic}[1]

\STATE \textbf{Input:} $M_{\text{full}}$,  $L$, $f$, $\widehat{\mathbf H}_{\mathrm{full}}(n)$, $\mathbf{C} = [c_1, \ldots, c_{M_{\text{full}}}]$, where $c_i$ is the coordinate of the $i$-th port
\STATE \textbf{Output:} $\widehat{\mathbf H}_L(n)$, set of selected ports (${L}^\star$)

\STATE Form $\bar{\mathbf{D}}_L$ using Algorithm 1
\STATE Select the top $f$ subsets from $\bar{\mathbf{D}}_L$ to form $\mathbf{A}_f$, where $\mathbf{A}_f$ is the matrix of selected top $f$ combinations.

\STATE Calculate sum rate for each combination in $\mathbf{A}_f$ using (26) to select the port combination with the highest sum rate.
\STATE \textbf{return} $\widehat{\mathbf H}_L(n), {L}^\star$
\end{algorithmic}
\end{algorithm}

\subsection{Sequential Port Selection Algorithm (SEQ)}
The second low-complexity algorithm we propose is motivated by scenarios with a small number of transmitters. In this approach, we perform port selection sequentially.
First, we partition the reconstructed port channels across the FAS into $L$ rows, each containing the same number of ports\footnote{%
If the total number of ports $M_{\text{full}}$ is not exactly divisible by $L$, 
the ports are allocated such that the sizes of the $L$ groups differ by at most one. 
This results in a virtual row representation, where 
$p = \lfloor M_{\text{full}}/L \rfloor$ and 
$r = \text{modulo}(M_{\text{full}}, L)$ specify the base number of ports per row 
and the number of rows receiving one additional port, respectively.}. 
These are referred to as ``virtual rows'' and the estimated channel matrix associated with the $r$-th virtual row can be denoted as
$\widehat{\mathbf{V}}_r = [\widehat{{\mathbf{v}}}_{r,1}^{\mathrm{T}}(n), \ldots,\widehat{{\mathbf{v}}}_{r,i}^{\mathrm{T}}(n),\ldots\widehat{{\mathbf{v}}}_{r,s_r}^{\mathrm{T}}(n)]^{\mathrm{T}} \in \mathbb{C}^{s_r\times U},
$
where $s_r$ is the total number of ports in the $r$-th virtual row, and the $1 \times U$ vector $\widehat{{\mathbf{v}}}_{r,i}(n)$
represents the reconstructed channel coefficients between the transmitters and the $i$-th port in the $r$-th virtual row at time index $n$. If $L=N$, the virtual rows are the same as the $N$ physical rows. After forming the virtual rows, SEQ selects one port from each virtual row sequentially, proceeding from one virtual row to the next. In step 1, the port with the strongest total channel power in
virtual row 1 is selected as
$k^\star=\arg\max_{i=1,\ldots,s_1}\|\widehat{\mathbf v}_{1,i}(n)\|^2$. The corresponding channel vector is denoted by $\widehat{\mathbf{t}}_1(n)$. In the $r$-th step ($r\geq2$), a candidate port is selected to minimize the metric $M_U=\sum_{u=1}^{U} [\mathrm{SINR}_u^{(r)}]^{-1}$. Here, $\mathrm{SINR}_u^{(r)}$ represents the SINR of transmitter $u$ given the intermediate $r \times U$ reconstructed channel matrix $\widehat{\mathbf{H}}_{\mathrm{temp}}$ formed by the ports selected from rows $1$ to $r$. For an LMMSE combiner, this SINR can be explicitly expressed \cite{heath2018foundations}
\begin{equation}
\mathrm{SINR}_u^{(r)}
=\Bigl[\bigl(\mathbf I+\tfrac{P}{\sigma^2}
\widehat{\mathbf H}_{\mathrm{temp}}^H
\widehat{\mathbf H}_{\mathrm{temp}}\bigr)^{-1}
\Bigr]_{uu}^{-1}-1.
\end{equation}
For instance, in the $r = 2$ step, the $\widehat{\mathbf{H}}_{\mathrm{temp}}$ is constructed by appending the reconstructed candidate channel vector from the second virtual row to the previously selected port channel, yielding $\widehat{\mathbf{H}}_{\text{temp}} = \begin{bmatrix} \widehat{\mathbf{t}}_1(n) \\ \widehat{{\mathbf{v}}}_{2,i}(n) \end{bmatrix}$. Applying the Sherman–Morrison formula \cite{maponi_solution_2007}, the matrix inverse inside the SINR expression yields to
\begingroup
\fontsize{8.5}{11}\selectfont
\begin{equation}\notag
\left(\mathbf{I} + \tfrac{P}{\sigma^2}\widehat{\mathbf{H}}_{\mathrm{temp}}^{H}\widehat{\mathbf{H}}_{\mathrm{temp}} \right)^{-1}
=
\tfrac{\sigma^2}{P}
\left(
\mathbf{B}^{-1}-
\frac{\mathbf{B}^{-1}\widehat{{\mathbf{v}}}_{2,i}^{H}(n)\widehat{{\mathbf{v}}}_{2,i}(n)\mathbf{B}^{-1}
}{1+\widehat{{\mathbf{v}}}_{2,i}(n)\mathbf{B}^{-1}\widehat{{\mathbf{v}}}_{2,i}^{H}(n)}
\right).
\end{equation}
\endgroup
Hence,
\begin{equation}
M_U=\sum_{k=1}^{U}
\Bigg(
\frac{P}{\sigma^2}
\Big[
(\mathbf{B}^{-1})_{kk}
-\tfrac{|\mathbf{x}_{i,k}|^2}
{1+\widehat{\mathbf{v}}_{2,i}(n)\mathbf{x}_i}
\Big]^{-1}-1
\Bigg)^{-1},
\end{equation}
where $\mathbf{B} = \frac{\sigma^2}{P}\mathbf{I} + \widehat{\mathbf{t}}_1^{H}(n)\widehat{\mathbf{t}}_1(n)$, $\mathbf{x}_i=\mathbf{B}^{-1}\widehat{{\mathbf{v}}}_{2,i}^{H}(n)$ and $\mathbf{x}_{i,k}$ is the $k$-th element of the column matrix $\mathbf{x}_i$. When the estimated SINRs are high, the $-1$ term in (29) can be neglected, yielding
\begin{equation}
M_U \approx
\frac{\sigma^2}{P}
\left(
\operatorname{tr}\!\left(\mathbf{B}^{-1}\right)
-
\frac{\mathbf{x}_{i}^H \mathbf{x}_{i}}
{1 + \widehat{{\mathbf{v}}}_{2,i}(n) \mathbf{x}_i}
\right).
\end{equation}

\begin{algorithm}[t]
\caption{Sequential Port Selection}
\begin{algorithmic}[1]

\STATE \textbf{Input:} $\{\widehat{\mathbf{V}}_r\}_{r=1}^{L}, \ L, \ P, \ \sigma^2$

\STATE \textbf{Output:} $\widehat{\mathbf{H}}_L(n), {L}^\star$

\STATE ${P}_i \gets \|\widehat{{\mathbf{v}}}_{1,i}(n)\|^2,\quad \forall\, \text{rows } \widehat{{\mathbf{v}}}_{1,i}(n) \in \widehat{\mathbf{V}}_{1}$
\STATE $k^\ast \gets \arg\max {P}_i$
\STATE $\widehat{\mathbf{t}}_1(n) \gets \widehat{{\mathbf{v}}}_{1,k^\ast}(n)$

\STATE $\mathbf{B}_{\mathrm{inv}} \gets \left(\frac{\sigma^2}{P} \mathbf{I} + \widehat{\mathbf{t}}_1^{H}(n) \widehat{\mathbf{t}}_1(n)\right)^{-1}$

\FOR{$r = 2$ \TO $L$}
    \FOR{each \text{row } $\widehat{{\mathbf{v}}}_{r,i}(n) \in \widehat{\mathbf{V}}_r$}
\STATE $\mathbf{x}_i \gets \mathbf{B}_{\mathrm{inv}}
\widehat{\mathbf{v}}_{r,i}^{H}(n); \quad
\rho_i \gets \mathbf{x}_i^{H}\mathbf{x}_i
\bigl(1+\widehat{\mathbf{v}}_{r,i}(n)\mathbf{x}_i\bigr)^{-1}$

    \ENDFOR
    \STATE $k^\ast \gets \arg\max \rho_i$
\STATE $\widehat{\mathbf{t}}_r(n) \gets
\widehat{\mathbf{v}}_{r,k^\ast}(n); \quad
\mathbf{x}_{k^\ast} \gets \mathbf{B}_{\mathrm{inv}}
\widehat{\mathbf{v}}_{r,k^\ast}^{H}(n)$

\STATE $\mathbf{B}_{\mathrm{inv}} \gets \mathbf{B}_{\mathrm{inv}}
-\mathbf{x}_{k^\ast}\mathbf{x}_{k^\ast}^{H}
\bigl(1+\widehat{\mathbf{v}}_{r,k^\ast}(n)\mathbf{x}_{k^\ast}\bigr)^{-1}$

\ENDFOR

\STATE \textbf{return}
$\widehat{\mathbf{H}}_L(n) \gets [\,\widehat{\mathbf{t}}_1^{\mathrm{T}}(n), \widehat{\mathbf{t}}_2^{\mathrm{T}}(n), \ldots, \widehat{\mathbf{t}}_L^{\mathrm{T}}(n)]^{\mathrm{T}}, {L}^\star$
\end{algorithmic}
\end{algorithm}
\noindent Therefore, maximization of $\tfrac{\mathbf{x}_i^{H}\mathbf{x}_i}{1+\widehat{{\mathbf{v}}}_{2,i}(n)\mathbf{x}_i}$ directly minimizes the metric $M_U$. This metric is chosen because it leads to an efficient implementation that bypasses full sum rate recalculation at every search step. Steps for $r>2$ follow a similar pattern as detailed in Algorithm 4. This method is particularly accurate for small numbers of transmitters, where this metric constitutes a dominant component of the sum rate expansion. For example, when $U=2$, $\sum_{u=1}^{2} \textrm{log}_2\left(1+ \mathrm{SINR}_u \right)=\log_2\!\left(1 + (\mathrm{SINR}_1 + \mathrm{SINR}_2)\left(1 + M_2^{-1}\right)\right)$. Clearly, $M_2$ acts as a principal driver of performance, whereas for large $U$ the structural relationship becomes less direct.
\subsection{Orthogonal Port Selection Algorithm (ORTH)}

The final algorithm considers the orthogonality between channels. In Rician fading with a strong LoS component, transmitters with similar angles-of-arrival tend to have highly correlated channels. Hence, maintaining some level of orthogonality among the selected channels is important for multi-user communication.

To address this, we propose an orthogonal port selection algorithm inspired by the semi-orthogonal user selection (SUS) method \cite{yoo2006optimality}. Similar to SEQ, ORTH operates on $\widehat{\mathbf H}_{\mathrm{full}}(n)$
using virtual rows. From each virtual row, the port with the highest
orthogonal power is selected using a Gram--Schmidt procedure. The pseudocode for this algorithm is shown in Algorithm~5.\footnote{Since Gram–Schmidt orthogonalization processes transmitter channels sequentially, the selected ports are sensitive to changes in transmitter ordering.}

\section{Performance Analysis}
In this section, we analyze the proposed GP-based reconstruction framework in terms of MSE and computational complexity. The analysis includes channel reconstruction MSE, the minimum achievable MSE for the special case $T_p=0$, which represents the worst case reconstruction setting since no past channel observations are available, and the complexity of the proposed reconstruction and port selection algorithms.
\subsection{MSE under Mean and Covariance Mismatch}

In this subsection, we analyze the reconstruction MSE under mismatch between
the true and employed channel statistics. Under Rician
fading, parameter estimation errors affect both the LoS
mean and NLoS covariance. This extends the covariance
mismatch analysis in~\cite{sbar} to account for LoS mean
errors in the considered multi-user FAS framework.
For transmitter $u$, the reconstruction MSE is defined as
\begin{equation}
E_u =
\mathbb E\left[
\left\|\widehat{\mathbf h}_u(n)-\mathbf h_u(n)\right\|^2
\right].
\end{equation}

\noindent\textbf{Lemma 1 (MSE under Mean and Covariance
Mismatch):}
Under Rician fading, treating the estimated Rician
parameters as fixed mismatch quantities, the channel
reconstruction MSE for transmitter $u$ is given by

\begingroup
\scriptsize
\setlength{\abovedisplayskip}{0pt}
\setlength{\abovedisplayshortskip}{0pt}
\setlength{\belowdisplayskip}{1pt}
\setlength{\belowdisplayshortskip}{1pt}
\setlength{\jot}{0pt}
\begin{align}
E_u={}&
\|\Delta\boldsymbol{\mu}_{u,\rm full}
-\mathbf K_u\Delta\bar{\boldsymbol{\mu}}_u\|^2
+\operatorname{Tr}\!\Big[
\mathbf K_u\big(
\boldsymbol{\Sigma}_u^{\rm NLoS,cov}(\mathbf X,\mathbf X)
+\sigma_{\rm LS}^2\mathbf I\big)\mathbf K_u^H
\notag\\
&-2\Re\big\{
\mathbf K_u\boldsymbol{\Sigma}_u^{\rm NLoS,cov}
(\mathbf X,\mathbf X_*)\big\}
+\boldsymbol{\Sigma}_u^{\rm NLoS,cov}
(\mathbf X_*,\mathbf X_*)\Big].
\end{align}
\endgroup
where $\operatorname{Tr}(\cdot)$ denotes the trace operator.

\textit{Proof:} See Appendix~A.

The first term captures LoS mean mismatch under the
employed GP reconstruction matrix, while the remaining
terms characterize NLoS reconstruction under covariance
mismatch.
Since $\mathbf K_u$ depends on the employed covariance, both mismatch effects can interact.
For Rayleigh fading, LoS mean errors vanish, and
Lemma~1 reduces to the covariance mismatch result by
replacing $\boldsymbol{\Sigma}_u^{\mathrm{NLoS,cov}}$
and $\boldsymbol{\Sigma}_u^{\mathrm{NLoS}}$
with $\boldsymbol{\Sigma}_u^{\mathrm{cov}}$
and $\boldsymbol{\Sigma}_u$, respectively,
where $\boldsymbol{\Sigma}_u^{\mathrm{cov}}$ and
$\boldsymbol{\Sigma}_u$ denote the true and employed
Rayleigh channel covariance matrices, respectively. The resulting MSE
expression is later used in Sec. VI-B to evaluate the impact of
port observation strategies on sum rate.
\subsection{Minimum Achievable MSE}

In this subsection, we derive an analytical MSE benchmark assuming perfectly known channel statistics, including the LoS mean under Rician fading. We consider the special case $T_p=0$, representing the worst case setting in terms of temporal information, and determine the minimum reconstruction MSE under full port observation.
For this special case, under Rayleigh fading, the true channel covariance matrix corresponding to
transmitter $u$ is given by $\bar{\boldsymbol{\Sigma}}_u=\beta_u\mathbf R_s$, and the minimum MSE is achieved when all ports are observed at the current time index, i.e.,
$\mathbf X=\mathbf X_\ast$. This leads to $\boldsymbol{\Sigma}^{\mathrm{cov}}_u(\mathbf X_\ast,\mathbf X_\ast)=\boldsymbol{\Sigma}^{\mathrm{cov}}_u(\mathbf X,\mathbf X_\ast)=\boldsymbol{\Sigma}^{\mathrm{cov}}_u(\mathbf X_\ast,\mathbf X)={\boldsymbol{\Sigma}}_u^{\mathrm{cov}}(\mathbf X,\mathbf X)=\bar{\boldsymbol{\Sigma}}_u$.

\begin{algorithm}[t]
\caption{Orthogonal Port Selection}
\label{alg:OP}
\begin{algorithmic}[1]

\STATE \textbf{Input:} $L,\ U,\ \{\widehat{\mathbf{V}}_r\}_{r=1}^{L}$,
numerical tolerance $\epsilon$
\STATE \textbf{Output:} $\widehat{\mathbf H}_L(n), {L}^\star$

\STATE Initialize $\widehat{\mathbf H}_L(n) \leftarrow [\,]$

\FOR{$r = 1 \to L$}
    \STATE Let
    $
    \mathbf{V}_r =
    [\widehat{{\mathbf{v}}}_{r,1}^{\mathrm{T}}(n), \ldots,
    \widehat{{\mathbf{v}}}_{r,s_r}^{\mathrm{T}}(n)]^{\mathrm{T}}
    $

    \FOR{$i = 1 \to s_r$}
        \STATE Form
        $
        \widehat{\mathbf{H}}_{\mathrm{temp}} =
        \begin{bmatrix}
        \widehat{\mathbf H}_L(n)\\
        \widehat{\mathbf v}_{r,i}(n)
        \end{bmatrix}
        $

        \FOR{$j = 1 \to U$}
            \STATE $\tilde{\mathbf h}_{j}^{\perp}
            \gets \widehat{\mathbf H}_{\mathrm{temp}}(:,j)$

            \FOR{$u = 1 \to j-1$}
                \STATE
                $\tilde{\mathbf h}_{j}^{\perp}
                \gets
                \tilde{\mathbf h}_{j}^{\perp}
                -
                \left(\mathbf q_u^{H}
                \tilde{\mathbf h}_{j}^{\perp}\right)\mathbf q_u$
            \ENDFOR

            \IF{$\|\tilde{\mathbf h}_{j}^{\perp}\| > \epsilon$}
                \STATE
                $\mathbf q_j
                \gets
                \tilde{\mathbf h}_{j}^{\perp}/
                \|\tilde{\mathbf h}_{j}^{\perp}\|$
            \ELSE
                \STATE $\mathbf q_j \gets \mathbf 0$
            \ENDIF
        \ENDFOR

        \STATE Compute orthogonal power:
        $
        P_{r,i}
        =
        \sum_{j=1}^{U}
        \left\|\tilde{\mathbf h}_{j}^{\perp}\right\|^{2}
        $

    \ENDFOR    
\STATE $k^* \gets \arg\max_i P_{r,i}; \quad
\widehat{\mathbf H}_L(n) \gets
\begin{bmatrix}
\widehat{\mathbf H}_L(n)\\
\widehat{\mathbf v}_{r,k^*}(n)
\end{bmatrix}$

\ENDFOR

\STATE \textbf{return} $\widehat{\mathbf H}_L(n), {L}^\star$

\end{algorithmic}
\end{algorithm}

\noindent\textbf{Lemma 2 (Minimum Achievable MSE):}
Assume that \(\mathbf R_s\) is a rank-\(r\) normalized spatial correlation matrix with positive eigenvalues
\(
\{\lambda_1,\lambda_2,\ldots,\lambda_r\}.
\)
Then, the minimum achievable MSE for reconstructing the channel of transmitter \(u\) under Rayleigh fading is given by
\begin{equation}
E_{u,\min}
=
\sum_{k=1}^{r}
\frac{
\beta_u \lambda_k \sigma_{\mathrm{LS}}^2
}{
\beta_u \lambda_k + \sigma_{\mathrm{LS}}^2
}.
\end{equation}
Furthermore, the total minimum achievable MSE across all \(U\) transmitters is given by
\begin{equation}
E_{\mathrm{total},\min}
=
\sum_{u=1}^{U}
\sum_{k=1}^{r}
\frac{
\beta_u \lambda_k \sigma_{\mathrm{LS}}^2
}{
\beta_u \lambda_k + \sigma_{\mathrm{LS}}^2
}.
\end{equation}
Accordingly, under the same special case $T_p=0$, for Rician fading, the total minimum achievable MSE for reconstructing the residual NLoS components across all \(U\) transmitters is given by
\begin{equation}
E_{\mathrm{total},\min}^{\mathrm{NLoS}}
=
\sum_{u=1}^{U}
\sum_{k=1}^{r}
\frac{
\frac{\beta_u}{K_u+1}\lambda_k \sigma_{\mathrm{LS}}^2
}{
\frac{\beta_u}{K_u+1}\lambda_k + \sigma_{\mathrm{LS}}^2
}.
\end{equation}
\textit{Proof:} See Appendix~B.

\noindent \textbf{Lemma 2} shows that, for the special case $T_p=0$ with full port observation, the minimum achievable reconstruction MSE under Rayleigh fading depends on the eigenvalue distribution of the spatial correlation matrix, the channel gains, and the observation noise variance ($\sigma_{\mathrm{LS}}^2$). For Rician fading, the corresponding residual NLoS reconstruction error additionally depends on the Rician $K$-factors.
\subsection{Computational Complexity}

    \subsubsection{GP reconstruction complexity} At each reconstruction step, the proposed GP framework utilizes
$
G(T_p+1)
$
spatio-temporal observations collected from \(G\) observed ports over \(T_p+1\) consecutive time instants. A direct GP implementation requires inversion of a \(G(T_p+1)\times G(T_p+1)\) covariance matrix together with predictive mean computation for all $M_\mathrm{full}$ ports. The covariance inversion incurs a complexity of
\(\mathcal O((GT_p)^3)\), while the predictive mean computation requires
\(\mathcal O(M_\mathrm{full}(GT_p)^2)\) for a single transmitter. Therefore, the overall reconstruction complexity per transmitter becomes
$
\mathcal O
\left(
G^3T_p^3
+
M_\mathrm{full}G^2T_p^2
\right).
$ Hence, for a system with \(U\) transmitters, the total computational complexity at each reconstruction step is
$
\mathcal O
\left(
G^3T_p^3U
+
M_\mathrm{full}UG^2T_p^2
\right).
$

    \subsubsection{Kronecker reduction} The GP framework exploits the approximate Kronecker separability of the spatio-temporal correlation matrix,
$
\mathbf R
\approx
\mathbf R_t
\otimes
\mathbf R_s,
$
which enables decoupled temporal and spatial processing. Consequently, at each reconstruction step, the covariance inversion complexity is reduced from
\(\mathcal O(G^3T_p^3U)\) to
$
\mathcal O(G^3U + T_p^3U),
$
while the predictive mean computation over all ports and transmitters requires only
$
\mathcal O(M_\mathrm{full}UGT_p).
$ Therefore, the overall complexity of the proposed GP reconstruction framework at each reconstruction step for $U$ transmitters is
$
\mathcal O
\left(
G^3U
+
T_p^3U
+
M_\mathrm{full}UGT_p
\right)
.
$

    \subsubsection{Rician parameter estimation complexity} Under Rician fading, additional complexity arises from angle-domain parameter estimation. Specifically, for each transmitter, at each reconstruction step, sample covariance computation per transmitter requires
\(\mathcal O(G^2T_p)\). The subsequent eigenvalue decomposition incurs complexity
of \(\mathcal O(G^3)\). Furthermore, the 2D angular grid search over \(N_\theta\) elevation-angle points and \(N_\phi\) azimuth-angle points requires complexity of
\(\mathcal O(N_\theta N_\phi G^2)\). Hence, the dominant complexity associated with Rician parameter estimation across all \(U\) transmitters at each reconstruction step becomes
$
\mathcal O
\left(
UN_\theta N_\phi G^2
\right).
$
\subsubsection{Port Selection Algorithm Complexity} We consider two benchmarks: optimal (OPT) selection,
which exhaustively evaluates all $\binom{M_{\mathrm{full}}}{L}$ port combinations, and random (RAND) selection, which selects $L$-ports uniformly at random.
Evaluating the sum rate for an $L$-port combination requires
$\mathcal{O}(LU^2)$. Thus, RAND, MS, and OPT have
complexities $\mathcal{O}(LU^2)$,
$\mathcal{O}(fLU^2)$, and
$\mathcal{O}\!\left(\binom{M_{\mathrm{full}}}{L}LU^2\right)$,
respectively.
SEQ evaluates $M_{\mathrm{full}}$ candidates using an
$\mathcal{O}(U^2)$ metric, giving
$\mathcal{O}(M_{\mathrm{full}}U^2)$, while ORTH requires
$\mathcal{O}(M_{\mathrm{full}}LU^2)$ due to Gram--Schmidt
operations. RAND has the lowest complexity but generally
lower performance, whereas OPT has the highest complexity.
For MS, the max-span predefined set $\bar{\mathbf D}_L$ is
precomputed and reused across channel estimation intervals.
The parameter $f$ controls the number of evaluated
combinations, allowing its complexity to be matched
to other methods and providing a performance--complexity
trade-off.

\section{Simulation Results}
\begin{figure}[tbp]
    \centering
    \includegraphics[width=0.33\textwidth,height=5.4cm]{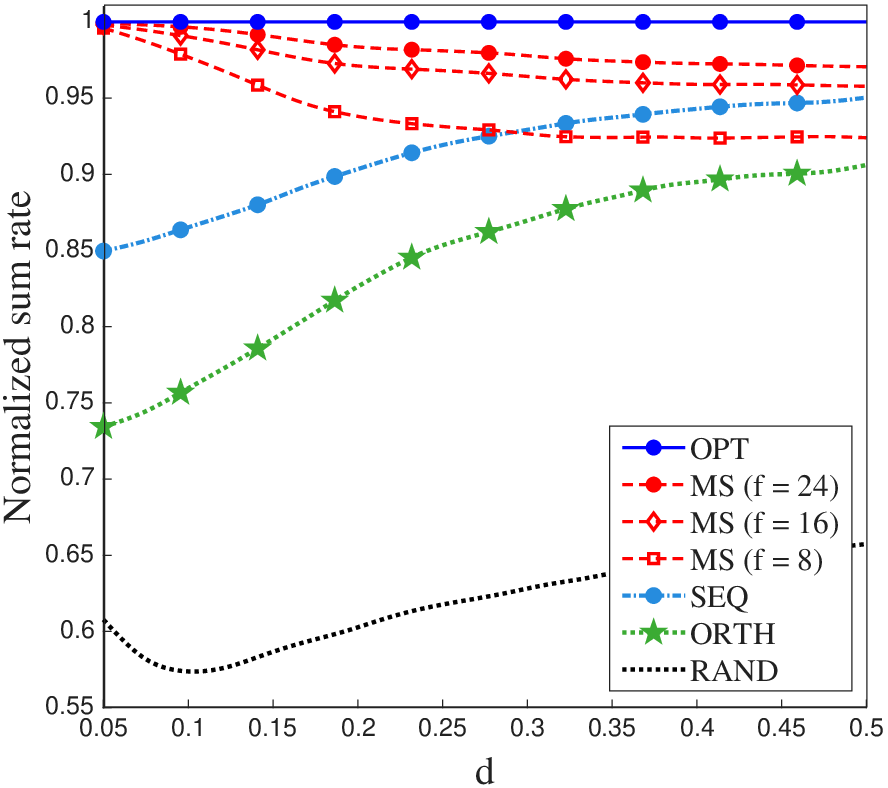} 
    \caption{Normalized sum rate vs. $d$ under Rician fading for a $4 \times 4$ FAS with $L=U=2$.}
\end{figure}

In this section, we present simulation results to evaluate the effectiveness of the proposed GP-based channel reconstruction framework, port observation strategy, and port selection algorithms in terms of sum rate performance. For comparison, we evaluate the instantaneous SINR at transmitter $u$ under imperfect CSI as follows\cite{SINR,evm}:
\begin{equation}
\resizebox{\columnwidth}{!}{$\displaystyle
\mathrm{SINR}_u\!\left(\widehat{\mathbf H}_{L}(n)\right)
=
\frac{
P\left|\mathbf w_u^{H}(n)\widehat{\mathbf h}_{Lu}(n)\right|^2
}{
P\left[
\sum_{\substack{j=1\\ j\neq u}}^{U}
\left|\mathbf w_u^{H}(n)\mathbf h_{Lj}(n)\right|^2
+
\left|\mathbf w_u^{H}(n)\mathbf e_{Lu}(n)\right|^2
\right]
+
\sigma^2\left\|\mathbf w_u(n)\right\|^2
}
$,}
\end{equation}
where $\mathbf e_{Lu}(n)
=
\mathbf h_{Lu}(n)
-
\widehat{\mathbf h}_{Lu}(n)$, and $\mathbf h_{Lu}(n)\in\mathbb C^{L\times 1}$ denotes the true channel vector of transmitter $u$ over the selected $L$-ports at time index $n$.
Accordingly, the achievable sum rate is given by
\begin{equation}
R\!\left(\widehat{\mathbf H}_{L}(n)\right)
=
B\sum_{u=1}^{U}
\log_2\!\left[
1+\mathrm{SINR}_u\!\left(\widehat{\mathbf H}_{L}(n)\right)
\right].
\end{equation}

Unless stated otherwise, for simplicity we assume equal transmit powers for all transmitters and set 
$P/\sigma^2=10$ dB and $\beta_u=1$, for $u=1,2,\ldots,U$. 
We set $d=\delta_x=\delta_y$ and $B=1$ Hz. 
Both Rayleigh and Rician fading channels are considered. 
For Rician fading, we set $K_u=10$, while $\theta_u$ and $\phi_u$ are randomly generated in each simulation with 
$\theta_u \in [0,\pi/2]$ and $\phi_u \in [0,\pi]$, respectively, for $u=1,2,\ldots,U$. The parameter $f$ of the MS is set such that its computational complexity matches that of ORTH. Moreover, for GP-based reconstruction, we set \(f_D=125\) Hz, \(T_s=1\) ms, \(C=U\), \(N_\theta=N_\phi=181\), and \(N_t=100\). We adopt $T_p=10$ and $G=5$ as the default settings. All results are averaged over 2000 independent channel
realizations of $N_t$ correlated time slots each,
without a fixed random seed.
\subsection{Port Selection Under Perfect CSI}
We first consider port selection under perfect CSI.
Fig.~3 shows the normalized sum rate (w.r.t. OPT)
versus $d$ for a $4\times4$ FAS with $L=U=2$
under Rician fading. Since the sum rates are normalized by OPT
at each $d$, its normalized value remains unity,
although its actual sum rate varies with $d$. OPT and RAND provide the highest
and lowest performance, respectively.
For MS, $f=8$, $16$, and $24$ yield complexities
comparable to SEQ, ORTH, and approximately $20\%$
of OPT, respectively.
Among the proposed suboptimal algorithms, MS achieves
the highest performance, particularly at small $d$,
by selecting spatially separated ports, resulting in
reduced channel correlation and multi-user interference.
Increasing $f$ improves performance at higher complexity,
with $f=24$ approaching OPT at considerably lower cost.
As discussed in Sec.~IV-B, SEQ approaches MS at larger
$d$ for fewer transmitters and matched complexity,
while consistently outperforming ORTH.

\subsection{Channel Reconstruction Performance}
In this subsection, the reconstructed CSI is referred
to as spatio-temporal Gaussian process (STGP) CSI.
We compare STGP with spatial Gaussian process (GP)
\cite{sbar}, compressed sensing-based orthogonal matching
pursuit (CS-OMP) \cite{cs-omp}, FAS
maximum-likelihood (FAS-ML) \cite{sbar}, and skip-enabled
channel estimation (SeCE) based on LMMSE \cite{lmmse_rich} for a $4\times4$ FAS with $G=5$ and $L=U=4$ under
Rayleigh fading. CS-OMP uses a $24\times24$ angular
grid and a normalized residual power stopping threshold of $0.1$. FAS-ML uses OMP initialization with up to four paths per transmitter,
followed by at most ten gradient-based refinement
iterations with an initial step size of $0.08$.
These settings were chosen to provide adequate angular resolution while limiting noise overfitting and computational cost.
SeCE is adapted to the 2D FAS by applying LMMSE channel estimation at selected ports and assigning the estimate of the nearest selected port to each unobserved port. Table~\ref{tab:recon_comparison} shows, across all considered port spacings, STGP achieves the
lowest reconstruction MSE\footnote{The MSE is computed by normalizing $E_u$
in (31) by the number of ports and averaging over
transmitters.}, with modest improvements over
spatial GP and more substantial gains over the other methods.

\begin{table}[t]
\centering
\caption{Reconstruction MSE versus normalized port
spacing for a $4\times4$ FAS with $G=5$ and $L=U=4$.}
\label{tab:recon_comparison}
\resizebox{\columnwidth}{!}{%
\begin{tabular}{cccccc}
\hline
$d$ & STGP & Spatial GP \cite{sbar} & CS-OMP \cite{cs-omp}& FAS-ML \cite{sbar}& SeCE \cite{lmmse_rich} \\
\hline
0.1 & 0.0232 & 0.0265 & 0.0461 & 0.0443 & 0.1653 \\
0.2 & 0.2254 & 0.2302 & 0.5654 & 0.5719 & 0.5413 \\
0.3 & 0.4078 & 0.4113 & 1.1083 & 1.1141 & 1.0252 \\
0.4 & 0.5735 & 0.5763 & 1.4108 & 1.4183 & 1.4793 \\
0.5 & 0.4679 & 0.4711 & 1.4123 & 1.4194 & 1.7732 \\
\hline
\end{tabular}%
}

\end{table}
\begin{table}[!t]
\centering
\caption{Estimated $\overline{K}_{\mathrm{dB}}$, $\overline{\beta}$, and $\epsilon_{\mathbf a}$ for a $4\times4$ FAS with $L=U=3$, $K_u=10$, and $\beta_u=1$, $u=1,2,3$.}
\label{tab:rician_params}
\renewcommand{\arraystretch}{1.15}
\setlength{\tabcolsep}{2.5pt}
\scriptsize
\begin{tabular}{|c|c|c|c|c|c|c|}
\hline
\multirow{2}{*}{\textbf{Observation Strategy}} 
& \multirow{2}{*}{\textbf{Metric}} 
& \multicolumn{5}{c|}{$\boldsymbol{d}$} \\
\cline{3-7}
& 
& $\boldsymbol{0.1}$ 
& $\boldsymbol{0.2}$ 
& $\boldsymbol{0.3}$ 
& $\boldsymbol{0.4}$ 
& $\boldsymbol{0.5}$ \\
\hline

\multirow{3}{*}{MSO}
& $\overline{K}_{\mathrm{dB}}$ & 11.33 & 11.08 & 10.94 &11.03  & 10.96 \\
\cline{2-7}
& $\overline{\beta}$ & \rule{0pt}{2.4ex} 1.00& 1.00 & 1.00 & 1.00 & 1.00 \\
\cline{2-7}
& $\epsilon_{\mathbf a}$ & 0.00 & 0.00 & 0.00 & 0.04 &0.09  \\
\hline

\multirow{3}{*}{SBO}
& $\overline{K}_{\mathrm{dB}}$ & 11.33 & 11.04 & 10.95 & 10.93 & 10.96 \\
\cline{2-7}
& $\overline{\beta}$ & \rule{0pt}{2.4ex} 1.00& 1.00 & 1.00 & 1.00 & 1.00 \\
\cline{2-7}
& $\epsilon_{\mathbf a}$ & 0.00 & 0.00 & 0.00 & 0.00 & 0.01 \\
\hline

\multirow{3}{*}{MMO}
& $\overline{K}_{\mathrm{dB}}$ & 11.36 & 11.04 & 10.98 & 11.00 & 10.94 \\
\cline{2-7}
& $\overline{\beta}$ & \rule{0pt}{2.4ex} 1.00& 1.00 & 1.00 & 1.00 & 1.00 \\
\cline{2-7}
& $\epsilon_{\mathbf a}$ & 0.00 & 0.00 & 0.01 & 0.01 & 0.01 \\
\hline

\multirow{3}{*}{RO}
& $\overline{K}_{\mathrm{dB}}$ & 11.87 & 11.24 & 11.00 & 11.00  & 10.98 \\
\cline{2-7}
& $\overline{\beta}$ & \rule{0pt}{2.4ex} 1.00& 1.00 & 1.00 & 1.00 & 1.00 \\
\cline{2-7}
& $\epsilon_{\mathbf a}$ & 0.00 & 0.00 & 0.00 & 0.01 & 0.01 \\
\hline

\multirow{2}{*}{True value}
& $\overline{K}_{\mathrm{dB}}$ & 10.00 & 10.00 & 10.00 & 10.00 & 10.00 \\
\cline{2-7}
& $\overline{\beta}$ & \rule{0pt}{2.4ex} 1.00& 1.00 & 1.00 & 1.00 & 1.00 \\
\hline
\end{tabular}
\end{table}

We now investigate the impact of different port
observation strategies. For the following evaluations, MS is employed
for port selection due to its favorable performance.
Four observation strategies are considered: MSO,
MSE-minimized observation (MMO), successive Bayesian
reconstructor observation (SBO), and RO.
MMO exhaustively selects the $G$ observation ports
that minimize the total GP reconstruction MSE across
all transmitters, assuming perfect knowledge of the
channel mean and covariance, as a special case of (32). For the special case $T_p=0$,
as $G$ approaches $M_{\mathrm{full}}$, the MMO reconstruction
MSE approaches the full-observation minimum MSE and
coincides with the expressions in (34) and (35) for
Rayleigh fading and the residual NLoS component under
Rician fading, respectively. In contrast, SBO successively
selects the observation port with the largest posterior
channel variance across all transmitters using the spatial
covariance matrix, following the method in \cite{sbar}.
Fig.~4 compares the sum rate against $d$ for different
observation strategies for a $4\times4$ FAS with $L=U=3$
under Rician fading. At small $d$, MSO, SBO, and MMO
achieve similar sum rates. As $d$ increases, MSO generally
provides the highest sum rate, while SBO shows comparable
performance at $d=0.24,0.29,0.45$, and $0.5$.
The abrupt variations in the SBO and MMO curves arise
because the observation ports chosen by these methods
depend on covariance information that varies with $d$;
specifically, SBO uses the spatial covariance matrix,
whereas MMO uses the spatio-temporal covariance matrix.
Hence, as $d$ changes, the selected observation port set
can switch discretely, causing abrupt changes in the
reconstructed CSI and the resulting sum rate.
Moreover, Jakes' correlation model varies non-monotonically
with $d$, further contributing to the fluctuations.
The overall trend is also influenced by the LoS component.
Although MMO minimizes the channel reconstruction MSE,
its sum rate performance degrades at larger $d$.
This is because MMO tends to select middle-region ports
to reduce the average reconstruction error, whereas these
observations are less effective in reconstructing the
spatially separated ports preferred by MS.
In contrast, MSO directly observes widely separated ports,
resulting in more accurately reconstructed channels at
those ports and higher sum rates.
Similar performance trends were also observed
under Rayleigh fading.
Overall, these results demonstrate the effectiveness
of MSO for STGP MS over the considered range of $d$.

\begin{figure}[t]    
    \centering
    \includegraphics[width=0.35\textwidth,height=5.3cm]{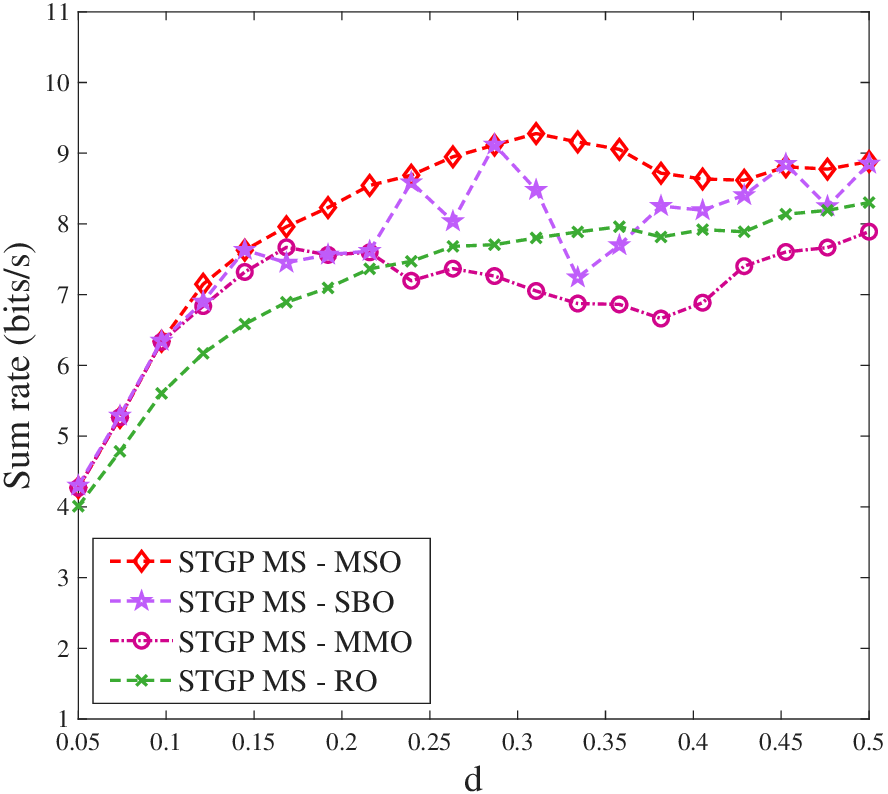}
    \caption{Sum rate vs. $d$ for a $4 \times 4$ FAS with $L=U=3$ using MS $(f=16)$ under Rician fading.}
\end{figure}

\begin{figure*}[t!]
    \centering
    \subfloat[]{
        \includegraphics[width=0.33\textwidth,height=5.4cm]{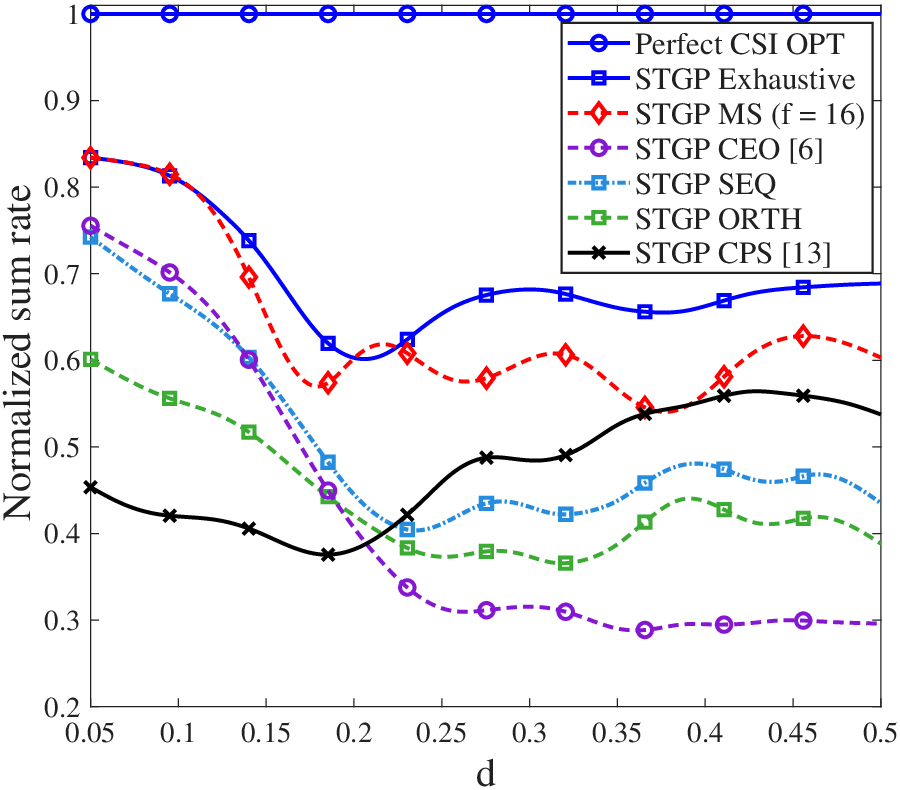}
    }
    \hspace{0.04\textwidth}
    \subfloat[]{
        \includegraphics[width=0.33\textwidth,height=5.4cm]{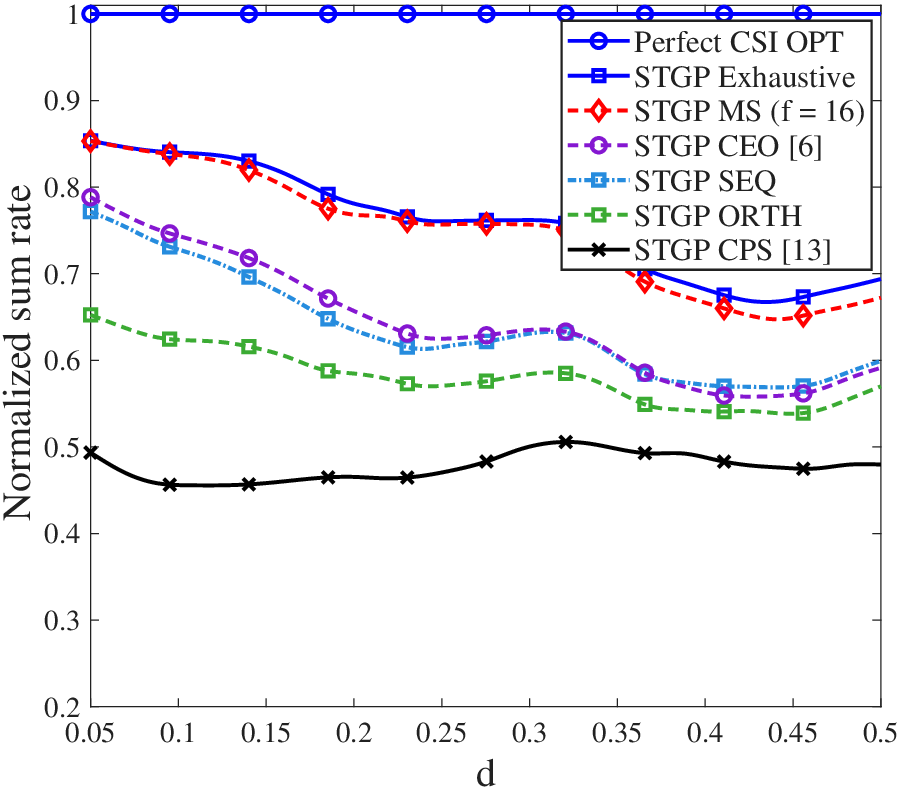}
    }
    \caption{Normalized sum rate vs. $d$ under (a) Rayleigh (b) Rician fading for a $4 \times 4$ FAS with $L=U=3$.}
\end{figure*}
Next, we evaluate the Rician parameter estimation accuracy, using the average estimated $K$-factor in dB ($\overline{K}_{\mathrm{dB}}$), the average of the estimated channel gains ($\overline{\beta}$), and the average steering vector mismatch ($\epsilon_{\mathbf a}$), defined as
$
\overline{K}_{\mathrm{dB}}
=
\frac{1}{U}\sum_{u=1}^{U}10\log_{10}(\widehat{K}_u),
\overline{\beta}
=
\frac{1}{U}\sum_{u=1}^{U}\widehat{\beta}_u,
$
and
$
\epsilon_{\mathbf a}
=
\frac{1}{U}\sum_{u=1}^{U}
\left(
1-
\frac{
\left|
\mathbf a_{\mathrm{full}}^H
(\widehat{\theta}_u,\widehat{\phi}_u)
\mathbf a_{\mathrm{full}}
(\theta_u,\phi_u)
\right|
}{
\bigl\lVert
\mathbf a_{\mathrm{full}}
(\widehat{\theta}_u,\widehat{\phi}_u)
\bigr\rVert
\bigl\lVert
\mathbf a_{\mathrm{full}}
(\theta_u,\phi_u)
\bigr\rVert
}
\right).
$
Table~II reports these metrics under different port observation strategies for a $4\times4$ FAS with $L=U=3$. The value of \(\overline{\beta}\) is accurately estimated, and
\(\overline{K}_{\mathrm{dB}}\) remains close to the true value for all strategies over the considered \(d\) range. These results confirm the reliability of the proposed \(K\)-factor and channel gain estimation method. At small $d$, all observation strategies provide sufficient spatial information to accurately predict the steering vectors. However, at larger $d$, MSO shows a small mismatch due to the increased sensitivity of angle estimation to the observation port geometry.

Under Rician fading, for the same $4\times4$ FAS with $L=U=3$ and $d=0.1$,
we further investigate the impact of the temporal history
$T_p$ and the number of observed ports $G$ on the normalized
sum rate. Table III presents the sum rate normalized by that of
perfect CSI OPT, which performs exhaustive port selection
using true CSI. The results are reported for varying $T_p$
with $G=5$ and varying $G$ with $T_p=10$.
Increasing $T_p$ from 10 to 20 improves the normalized
sum rate by only 0.68 percentage points, while increasing
$G$ from 5 to 10 yields a 5.76 percentage point improvement,
at the cost of doubling the number of observed ports.
These results support $T_p=10$ and $G=5$ as a reasonable performance--complexity trade-off.

We then assess the robustness of GP reconstruction
to parameter mismatch for a $4\times4$ FAS under
Rician fading with $L=U=3$, $G=5$, $T_p=10$,
and $d=0.1$. Table~IV reports the percentage MSE
increase relative to the matched-parameter case
(MSE $=0.01214$). In each test, one parameter
used in the GP reconstruction model is perturbed,
while the remaining parameters are kept at their true values.
Spatial correlation mismatch is introduced by
scaling inter-port spacing in the assumed Jakes correlation 
(i.e., $\mathbf R_s$) by $\pm10\%$. The assumed Doppler
frequency $f_D$ is varied by $\pm10\%$, while
average channel gain $\beta_u$ and Rician
$K$-factor $K_u$ are each perturbed by
$\pm1.5$ dB for all transmitters.
Negative and positive offsets denote decreases and increases in the assumed parameter values, respectively.
The MSE is computed by dividing $E_u$ in (31)
by the number of ports and averaging over
transmitters. Spatial correlation and $K$-factor
mismatches increase MSE by less than $1.6\%$,
Doppler mismatch by up to $4.44\%$, and
average channel gain mismatch by up to $12.50\%$.
However, Table~II shows accurate channel gain
estimation, helping limit this degradation.
Overall, these results demonstrate reasonable
robustness to parameter mismatch.

\subsection{GP-based Port Selection}
Next, we perform port selection using reconstructed CSI.
Since MSO provides promising performance among the
considered observation strategies, it is used for port
observation in this subsection. Fig.~5 illustrates the
normalized sum rate (w.r.t. perfect CSI OPT) against $d$ for a $4\times4$ FAS
with $L=U=3$ under Rayleigh and Rician fading.
In contrast, STGP Exhaustive performs exhaustive port
selection using reconstructed CSI. STGP CEO employs
cross-entropy optimization \cite{ceo}, while STGP CPS
selects the $L$ ports with the highest channel powers
based on reconstructed CSI \cite{stgp}. The approximate selection complexities of CEO and CPS are
$O(ISLU^2+IM_{\mathrm{full}})$ and
$O(M_{\mathrm{full}}U+M_{\mathrm{full}}\log M_{\mathrm{full}})$,
respectively, where $I$ and $S$ denote the number of CEO
iterations and samples per iteration. For a fair comparison, CEO uses eight candidate samples
per iteration, two iterations, an elite fraction of 0.25,
and a smoothing factor of 0.7, matching the 16 candidate
evaluations of MS ($f=16$).
As $d$ increases, STGP-based performance generally
decreases due to weaker spatial correlation between observed
and unobserved ports, making GP reconstruction more challenging.

Fig.~5(a) shows the results under Rayleigh fading.
Among the suboptimal algorithms, STGP MS generally
achieves the highest sum rate across the considered
port spacings. 
STGP SEQ consistently outperforms STGP ORTH. At larger
$d$, STGP CEO exhibits relatively lower performance,
while STGP CPS becomes competitive with STGP MS.
Interestingly, STGP MS slightly outperforms STGP Exhaustive
around $d=0.20$--$0.23$. This is because all STGP
schemes select ports using reconstructed CSI, and
the port set maximizing the estimated sum rate
$\widehat{R}(\widehat{\mathbf H}_L(n))$ does not
necessarily maximize the achievable sum rate
$R(\widehat{\mathbf H}_L(n))$ evaluated using
(36)--(37). Furthermore, the absence of a LoS
component makes the reconstructed channel more
sensitive to spatial correlation variations with
$d$, resulting in visible fluctuations.

\begin{table}[t]
\centering
\caption{The variation of normalized sum rate with $T_p$ and $G$.}
\label{tab:Tp_G}
\begin{tabular}{cc|cc}
\hline
$T_p$ & Normalized sum rate & $G$ & Normalized sum rate\\
\hline
0  & 0.6800 & 3  & 0.6550\\
5  & 0.7563 & 4  & 0.7652\\
10 & 0.7734 & 5  & 0.7734\\
15 & 0.7779 & 6  & 0.7801\\
20 & 0.7802 & 10 & 0.8310\\
\hline
\end{tabular}
\end{table}

\begin{table}[t]
\centering
\caption{Increment of reconstruction MSE under parameter mismatch.}
\label{tab:mismatch}
\begingroup
\footnotesize
\setlength{\tabcolsep}{3pt}
\resizebox{\columnwidth}{!}{%
\begin{tabular}{@{}lcc@{}}
\hline
\multicolumn{1}{c}{Parameter (offset)} &
Negative offset & Positive offset\\
\hline
\shortstack[l]{Spatial correlation (inter-port spacing $\pm10\%$)}
& 1.14\% & 1.25\%\\
Doppler frequency $f_D$ ($\pm10\%$)
& 4.44\% & 2.91\%\\
Average channel gain $\beta_u$ ($\pm1.5$ dB)
& 12.50\% & 10.02\%\\
Rician $K$-factor $K_u$ ($\pm1.5$ dB)
& 1.14\% & 1.55\%\\
\hline
\end{tabular}%
}
\endgroup

\end{table}

Fig.~5(b) presents the results under Rician fading,
where the estimated LoS component is combined with
the GP-reconstructed NLoS component, as described
in Sec.~III-C. STGP MS again achieves the highest
sum rate among the suboptimal methods and remains
closest to STGP Exhaustive. STGP SEQ and STGP CEO exhibit
intermediate performance, whereas STGP ORTH and
STGP CPS generally achieve lower sum rates.
Compared with Rayleigh fading, the LoS component
contributes to smoother performance variations
with $d$. A diagnostic evaluation shows that LMMSE receiver design
errors contribute more to sum rate loss than port
selection errors under reconstructed CSI.

These results show that MS performs well not only at small
port spacings, as expected from its original design, but
also across all considered scenarios. Its strong performance
under reconstructed CSI is partly attributed to the
observation design. Since both MSO and MS favor spatially
separated ports, the ports preferred by MS are often well
represented during GP reconstruction, improving CSI
reliability and sum rate performance. In contrast, SEQ
and ORTH are more sensitive to CSI reconstruction errors.
Under perfect CSI, SEQ and ORTH perform well in their
respective operating regimes, namely a small number of
transmitters and strong-LoS Rician fading \cite{icc26}.
Therefore, MS is a suitable general purpose choice under
reconstructed CSI, while SEQ and ORTH can be preferred
when their respective operating conditions dominate
and sufficiently accurate CSI is available.

Finally, to evaluate performance across different FAS sizes
and transmitter counts under Rician fading, Fig.~6 presents
the sum rate of STGP MS versus $d$.
We consider $4\times4$ ($L=U=4,6$) and $8\times8$
($L=U=2,4$) FASs, with $G=5$ and $f=16$ and $f=64$,
respectively. It is evident that increasing the number of transmitters
improves the sum rate for both FAS sizes. Interestingly, at $d=0.05$, the $8\times8$ FAS with $L=U=2$ also outperforms both $4\times4$
configurations, highlighting the benefit of a
larger port grid at small port spacings. However, for $L=U=4$,
the $8\times8$ FAS outperforms the $4\times4$ FAS at
smaller port spacings but performs worse at larger
spacings. This is because only $G=5$ ports are observed, and weaker
spatial correlation at larger $d$ makes reconstruction of
the remaining $8\times8$ FAS ports more challenging.
Overall, these results highlight the impact of FAS size and port spacing on the performance of the proposed schemes.

\begin{figure}[t]
    \centering
    \includegraphics[width=0.32\textwidth,height=5.4cm]{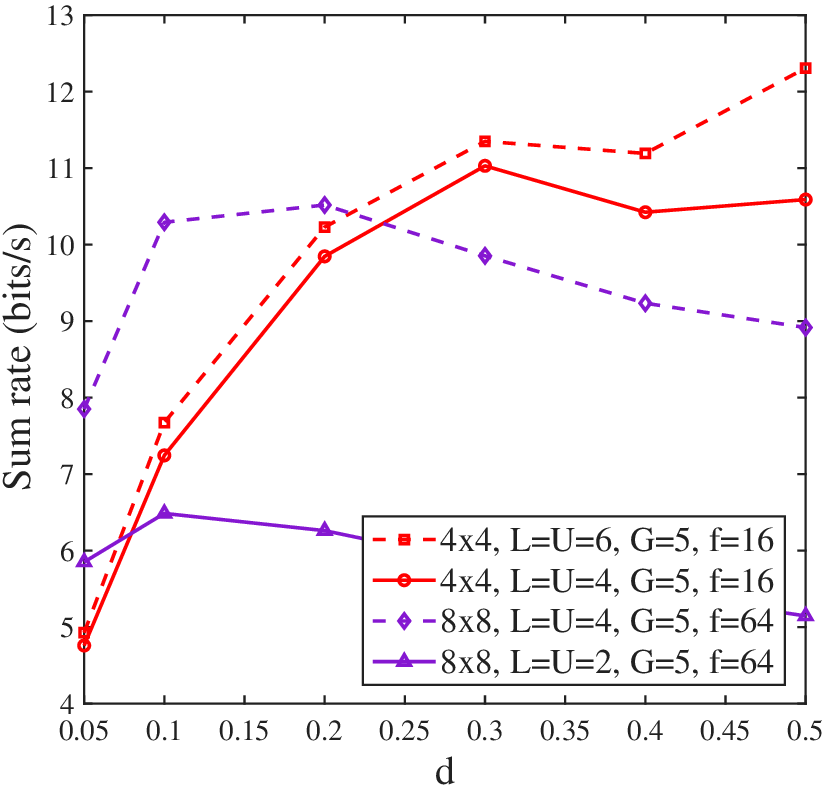}
    \caption{Sum rate of STGP MS vs. $d$ for different FAS configurations.}
    \label{fig:scalability}
\end{figure}
\section{Conclusion}
In this paper, we propose a pilot-efficient, GP-based channel reconstruction framework for multi-user FAS under Rayleigh and Rician fading channels. By exploiting spatio-temporal correlation, our approach reconstructs the full channel matrix from a limited number of noisy port observations. Furthermore, we introduce a geometry-based observation strategy that selects spatially separated ports without requiring prior CSI, alongside three low-complexity port selection algorithms, namely MS, SEQ, and ORTH. The observation strategy particularly benefits MS by providing reliable reconstructed CSI at spatially separated ports. Simulation results demonstrate that MS provides a general and robust solution, especially at small port spacings, while SEQ and ORTH also achieve competitive performance. Furthermore, MS offers a flexible performance–complexity trade-off through its design parameter. An interesting direction for future work is to investigate GP-based channel reconstruction under unknown spatial channel correlation and assess its effectiveness under such conditions.
\appendices
\section{Proof of {\normalfont\normalsize \textbf{Lemma 1}}}

To prove Lemma~1, we derive the reconstruction MSE for
transmitter $u$ under LoS mean and NLoS covariance mismatch.
From the Rician channel model, the true channel and noisy
observations of transmitter $u$ are expressed as
$\mathbf h_u(n)=\boldsymbol{\mu}_{u,\rm full}^{\rm true}
+\mathbf g_u(\mathbf X_*)$ and
$\mathbf y_u=\bar{\boldsymbol{\mu}}_u^{\rm true}
+\mathbf g_u(\mathbf X)+\mathbf n_{\rm LS,u}$,
respectively, where $\mathbf g_u$ denotes the true
zero-mean NLoS component of transmitter $u$ and
$\mathbf n_{\rm LS,u}\sim
\mathcal{CN}(\mathbf 0,\sigma_{\rm LS}^2
\mathbf I_{G(T_p+1)})$
denotes the corresponding LS estimation noise.
Using the GP reconstruction in Sec.~III-C,
$\widehat{\mathbf h}_u(n)=
\widehat{\boldsymbol{\mu}}_{u,\rm full}
+\mathbf K_u(\mathbf y_u-\bar{\boldsymbol{\mu}}_u)$.
Substituting the observation model and using the
mean errors defined in Sec.~III-C gives
\begin{align}
\widehat{\mathbf h}_u(n)-\mathbf h_u(n)
={}&\Delta\boldsymbol{\mu}_{u,\rm full}
-\mathbf K_u\Delta\bar{\boldsymbol{\mu}}_u
\notag\\
&+\mathbf K_u(\mathbf g_u(\mathbf X)
+\mathbf n_{\rm LS,u})
-\mathbf g_u(\mathbf X_*).
\end{align}
Treating the estimated parameters as fixed mismatch
quantities, the mean-error contribution is deterministic.
Since the NLoS component and LS estimation noise are zero mean,
the corresponding cross terms vanish. Hence, from (31),
\begin{equation}
\hbox{$\displaystyle
\begin{aligned}
E_u={}&
\|\Delta\boldsymbol{\mu}_{u,\rm full}
-\mathbf K_u\Delta\bar{\boldsymbol{\mu}}_u\|^2
\\
&+\mathbb E\!\left[
\left\|\mathbf K_u
(\mathbf g_u(\mathbf X)+\mathbf n_{\rm LS,u})
-\mathbf g_u(\mathbf X_*)\right\|^2
\right].
\end{aligned}$}
\end{equation}
Let $\boldsymbol{\eta}_u=
\mathbf g_u(\mathbf X)+\mathbf n_{\rm LS,u}$.
Using the true NLoS covariance, we obtain
\begingroup
\begin{align*}
\mathbb E[\boldsymbol{\eta}_u\boldsymbol{\eta}_u^H]
={}&
\boldsymbol{\Sigma}_u^{\rm NLoS,cov}
(\mathbf X,\mathbf X)
+\sigma_{\rm LS}^2\mathbf I,\\
\mathbb E[\boldsymbol{\eta}_u\mathbf g_u(\mathbf X_*)^H]
={}&
\boldsymbol{\Sigma}_u^{\rm NLoS,cov}
(\mathbf X,\mathbf X_*),\\
\mathbb E[\mathbf g_u(\mathbf X_*)
\mathbf g_u(\mathbf X_*)^H]
={}&
\boldsymbol{\Sigma}_u^{\rm NLoS,cov}
(\mathbf X_*,\mathbf X_*).
\end{align*}
\endgroup
Using
$
\|\mathbf a\|^2=\mathrm{Tr}(\mathbf a\mathbf a^H),
$ and substituting these covariance relations to (39), the
reconstruction MSE of transmitter $u$ becomes
\begin{equation}
\hbox{\footnotesize$\displaystyle
\begin{aligned}
E_u={}&
\|\Delta\boldsymbol{\mu}_{u,\rm full}
-\mathbf K_u\Delta\bar{\boldsymbol{\mu}}_u\|^2
+\operatorname{Tr}\!\Big[
\mathbf K_u\big(
\boldsymbol{\Sigma}_u^{\rm NLoS,cov}(\mathbf X,\mathbf X)
+\sigma_{\rm LS}^2\mathbf I\big)\mathbf K_u^H\\
&-2\Re\big\{
\mathbf K_u\boldsymbol{\Sigma}_u^{\rm NLoS,cov}
(\mathbf X,\mathbf X_*)\big\}
+\boldsymbol{\Sigma}_u^{\rm NLoS,cov}
(\mathbf X_*,\mathbf X_*)\Big].
\end{aligned}$}
\end{equation}
This completes the proof.
\section{Proof of {\normalfont\normalsize \textbf{Lemma 2}}}

We first consider the Rayleigh fading scenario.
For notational simplicity, define
$\mathbf M_u=\boldsymbol{\Sigma}_u^{\mathrm{cov}}(\mathbf X,\mathbf X)+\sigma_{\mathrm{LS}}^2\mathbf I$,
$\mathbf C_u=\boldsymbol{\Sigma}_u^{\mathrm{cov}}(\mathbf X,\mathbf X_*)$,
and $\mathbf D_u=\boldsymbol{\Sigma}_u^{\mathrm{cov}}(\mathbf X_*,\mathbf X_*)$.
For Rayleigh fading, the LoS mean errors vanish, and
Lemma~1 reduces to the covariance mismatch result by
replacing $\boldsymbol{\Sigma}_u^{\rm NLoS,cov}$
and $\boldsymbol{\Sigma}_u^{\rm NLoS}$ with
$\boldsymbol{\Sigma}_u^{\rm cov}$ and
$\boldsymbol{\Sigma}_u$, respectively. Hence, the MSE of transmitter $u$
can be expressed as\footnote{We assume that covariance matrices are real, and hence the Hermitian transpose reduces to the ordinary transpose.}
\begin{equation}
E_u
=
\mathrm{Tr}
\left(
\mathbf K_u\mathbf M_u\mathbf K_u^T
\right)
-
2
\mathrm{Tr}
\left(
\mathbf K_u\mathbf C_u
\right)
+
\mathrm{Tr}
\left(
\mathbf D_u
\right).
\end{equation}
To obtain the minimum MSE for a given observation port set, we optimize \(E_u\) with respect to
\(\mathbf K_u\). Taking the partial derivative gives
$
\frac{\partial E_u}{\partial \mathbf K_u}
=
2\mathbf K_u\mathbf M_u
-
2\mathbf C_u^T.
$
Setting 
\(
\frac{\partial E_u}{\partial \mathbf K_u}=0
\)
yields
\begin{equation}
\mathbf K_u
=
\mathbf C_u^T
\mathbf M_u^{-1}.
\end{equation}
This shows that the minimum MSE for a given observation set is achieved when the employed GP kernel exactly matches the true covariance matrix. Substituting (42) into (41) yields
\begin{align}
E_{u}
&=
\mathrm{Tr}
\left(
\mathbf D_u
\right)
-
\mathrm{Tr}
\left(
\mathbf C_u^T
\mathbf M_u^{-1}
\mathbf C_u
\right).
\end{align}
Hence,
$
E_{u}
=
\mathrm{Tr}
\left(
\mathbf D_u
-
\mathbf C_u^T
\mathbf M_u^{-1}
\mathbf C_u
\right),
$
which is exactly the trace of the posterior covariance matrix.
In GP regression, the posterior uncertainty decreases as the number of available observations increases. Therefore, we consider the special case $T_p=0$, where only observations at the current time index are used, representing the worst case reconstruction setting. Consequently, under this special case, the channel reconstruction MSE is minimized when all channel coefficients are observed at the current time index. In this full port observation case,
$
\mathbf X=\mathbf X_*,
$
and the posterior covariance matrix becomes
$
\bar{\boldsymbol{\Sigma}}_u
-
\bar{\boldsymbol{\Sigma}}_u
\left(
\bar{\boldsymbol{\Sigma}}_u
+
\sigma_{\mathrm{LS}}^2\mathbf I
\right)^{-1}
\bar{\boldsymbol{\Sigma}}_u,
$
where
$
\bar{\boldsymbol{\Sigma}}_u
=
{\boldsymbol{\Sigma}}_u^{\mathrm{cov}}(\mathbf X_*,\mathbf X_*)={\boldsymbol{\Sigma}}_u^{\mathrm{cov}}(\mathbf X,\mathbf X_*)={\boldsymbol{\Sigma}}_u^{\mathrm{cov}}(\mathbf X_*,\mathbf X)={\boldsymbol{\Sigma}}_u^{\mathrm{cov}}(\mathbf X,\mathbf X)
$ denotes the true channel covariance matrix for transmitter $u$ under Rayleigh fading for the special case \mbox{$T_p=0.$}
Therefore,
$
E_{u,\min}
=
\mathrm{Tr}
\left[
\bar{\boldsymbol{\Sigma}}_u
-
\bar{\boldsymbol{\Sigma}}_u
\left(
\bar{\boldsymbol{\Sigma}}_u
+
\sigma_{\mathrm{LS}}^2\mathbf I
\right)^{-1}
\bar{\boldsymbol{\Sigma}}_u
\right].
$
Using the Sherman--Morrison--Woodbury identity,
$E_{u,\min}
=\mathrm{Tr}\!\left[
\left(\bar{\boldsymbol{\Sigma}}_u^{-1}
+\sigma_{\mathrm{LS}}^{-2}\mathbf I\right)^{-1}
\right]$.
Since \(\mathbf R(\mathbf X_*,\mathbf X_*)=\mathbf R_s\), we have
\(\bar{\boldsymbol{\Sigma}}_u=\beta_u\mathbf R_s\),
where \({\mathbf R_s}\) is a rank-\(r\) spatial correlation matrix, and \(\mathbf U\) denotes the orthogonal eigenvector matrix of \({\mathbf R_s}\). Using eigenvalue decomposition,
$
{\mathbf R_s}
=
\mathbf U
\mathrm{diag}
(\lambda_1,\lambda_2,\ldots,\lambda_r)
\mathbf U^H.
$
Then,
$\bar{\boldsymbol{\Sigma}}_u^{-1}
=\mathbf U\operatorname{diag}
\!\left(\tfrac{1}{\beta_u\lambda_1},
\ldots,\tfrac{1}{\beta_u\lambda_r}\right)
\mathbf U^H$.
Therefore,
$\bigl(\bar{\boldsymbol{\Sigma}}_u^{-1}
+\sigma_{\mathrm{LS}}^{-2}\mathbf I\bigr)^{-1}
=\mathbf U\operatorname{diag}_{k=1}^{r}
\!\left(\tfrac{\beta_u\lambda_k\sigma_{\mathrm{LS}}^2}
{\beta_u\lambda_k+\sigma_{\mathrm{LS}}^2}\right)
\mathbf U^H$.
Taking the trace gives
$
E_{u,\min}
=
\sum_{k=1}^{r}
\frac{
\beta_u\lambda_k\sigma_{\mathrm{LS}}^2
}{
\beta_u\lambda_k+\sigma_{\mathrm{LS}}^2
}.
$
Since the transmitters are reconstructed independently, the total minimum MSE across all \(U\) transmitters is
\begin{equation}
E_{\mathrm{total},\min}
=
\sum_{u=1}^{U}
\sum_{k=1}^{r}
\frac{
\beta_u\lambda_k\sigma_{\mathrm{LS}}^2
}{
\beta_u\lambda_k+\sigma_{\mathrm{LS}}^2
}.
\end{equation}
For Rician fading, GP reconstruction is applied to the
residual NLoS component. Under $T_p=0$, assuming perfect
LoS mean estimation and matched NLoS covariance, the
true full port NLoS covariance for transmitter $u$ is
$
\bar{\boldsymbol{\Sigma}}_u^{\mathrm{NLoS}}
=
\boldsymbol{\Sigma}_u^{\mathrm{NLoS,cov}}
(\mathbf X_*,\mathbf X_*)
=
\frac{\beta_u}{K_u+1}\mathbf R_s.
$
Following the Rayleigh fading derivation, the minimum
total reconstruction MSE for the residual NLoS components
is given by
\begin{equation}
E_{\mathrm{total},\min}^{\mathrm{NLoS}}
=
\sum_{u=1}^{U}
\sum_{k=1}^{r}
\frac{
\frac{\beta_u}{K_u+1}\lambda_k
\sigma_{\mathrm{LS}}^2
}{
\frac{\beta_u}{K_u+1}\lambda_k
+\sigma_{\mathrm{LS}}^2
}.
\end{equation}
This completes the proof.
\bibliographystyle{IEEEtran}
\bibliography{references}
 
\end{document}